\documentclass[runningheads]{llncs}

\usepackage[T1]{fontenc}
\usepackage[scale=0.82]{plex-mono}

\usepackage{graphicx}
\usepackage{amsmath}
\usepackage{amssymb}

\usepackage{booktabs}
\usepackage{array}
\usepackage{tabularx}
\usepackage{enumitem}
\usepackage{listings}
\usepackage{upquote}
\usepackage[table]{xcolor}
\usepackage{tikz}
\usetikzlibrary{arrows.meta,positioning,calc,shapes.multipart,fit,backgrounds,patterns}
\usepackage{float}
\usepackage{placeins}
\usepackage{xspace}
\usepackage{hyperref}
\usepackage{orcidlink}

\renewcommand{\orcidID}[1]{\,\orcidlink{#1}}
\hypersetup{
  colorlinks=true,
  linkcolor=blue!55!black,
  citecolor=blue!55!black,
  urlcolor=blue!65!black
}

\definecolor{codecm}{RGB}{85,92,102}
\definecolor{svkw}{RGB}{15,48,128}
\definecolor{passbg}{RGB}{234,246,237}
\definecolor{passfg}{RGB}{22,108,48}
\definecolor{warnbg}{RGB}{253,246,227}
\definecolor{warnfg}{RGB}{168,96,6}
\definecolor{failfg}{RGB}{150,155,162}
\definecolor{tcbfg}{RGB}{155,48,48}
\newcommand{\tcbtag}{\textcolor{tcbfg}{\textbf{(TCB)}}}
\newcommand{\certtag}{\textcolor{passfg}{\textbf{(Cert.)}}}
\newcommand{\cpass}[1]{\cellcolor{passbg}\textcolor{passfg}{\textbf{#1}}}
\newcommand{\cwarn}[1]{\cellcolor{warnbg}\textcolor{warnfg}{#1}}
\newcommand{\cfail}[1]{\textcolor{failfg}{#1}}

\lstdefinelanguage{SystemVerilogMini}{
  morekeywords={module,endmodule,input,output,logic,wire,reg,always_ff,posedge,
                begin,end,automatic,if,else,assign},
  sensitive=true,
  morecomment=[l]{//},
}

\lstdefinestyle{svstyle}{
  language=SystemVerilogMini,
  basicstyle=\ttfamily\fontsize{8.0}{9.8}\selectfont,
  keywordstyle=\color{svkw}\bfseries,
  commentstyle=\color{codecm}\itshape,
  frame=none,
  xleftmargin=8pt,
  xrightmargin=8pt,
  aboveskip=6pt,
  belowskip=5pt,
  columns=fixed,
  keepspaces=true,
  showstringspaces=false,
  breaklines=false,
}

\newcommand{\cyclith}{\texorpdfstring{\textsc{Cyclith}}{Cyclith}\xspace}
\newcommand{\sref}[1]{\textbf{\ref{#1}}}

\begin{document}

\title{\cyclith: Importing SystemVerilog RTL into Rocq with Certified Bit-Precise Cycle Semantics}
\titlerunning{\cyclith}

\author{Juxin Niu\inst{1}\orcidID{0009-0004-8223-4245} \and Yuxin Du\inst{1}\orcidID{0009-0001-7017-5805} \and
Zhe Jiang\inst{2}\orcidID{0000-0003-3737-6653} \and
Nan Guan\inst{1}\orcidID{0000-0001-5274-1095}}
\authorrunning{J. Niu et~al.}
\institute{Department of Computer Science, City University of Hong Kong, Hong Kong, China\\
\email{juxin.niu@my.cityu.edu.hk}, \email{yuxindu8-c@my.cityu.edu.hk}, \email{nanguan@cityu.edu.hk} \and
School of Integrated Circuits, Southeast University, Nanjing, China\\
\email{zhejiang.arch@gmail.com}}

\maketitle

\begin{abstract}

Foundational verification of SystemVerilog RTL in a proof assistant requires a formal model that is both amenable to deductive reasoning and faithful to event-driven scheduling semantics.
Existing translators from RTL to proof assistants either delegate behavioral lowering to unverified synthesis tools or uncertified emitters, or restrict input to narrow Verilog subsets.
We present \cyclith, an open-source tool that bridges this gap by translating a synchronous, two-state subset of SystemVerilog into kernel-certified, bit-precise cycle-level transition systems in Rocq.
By decoupling slang static elaboration from an in-kernel semantic backend in Rocq via a typed intermediate representation, \cyclith supports modern, off-the-shelf SystemVerilog designs while certifying equivalence to a formalized IEEE scheduling semantics.
Furthermore, \cyclith introduces selective flattening for modular verification and external IP composition.
Our evaluation shows that \cyclith achieves substantially higher automated translation coverage than existing tools while maintaining a clearly delimited trusted computing base.
\cyclith is available at \url{https://github.com/niujuxin/Cyclith-Rocq}.
\end{abstract}

\section{Introduction}
\label{sec:intro}

Interactive proof assistants such as Rocq~\cite{rocq} enable foundational verification of RTL hardware. By expressing functional and architectural invariants in higher-order logic, they reduce the trusted computing base (TCB) to a small proof-checking kernel together with the formalized semantics and specification. For SystemVerilog designs, realizing this guarantee requires a formal model in the proof assistant that is equivalent to the IEEE~1800 event-driven scheduling semantics~\cite{ieee1800-2023}. This correspondence ensures that verified properties apply directly to the actual RTL rather than an idealized abstraction. Achieving it, however, is challenging. Rewriting a hardware module by hand in a proof assistant or lowering RTL into a simplified cycle-level model with an unverified translator introduces a semantic gap into the TCB. SystemVerilog involves subtle interactions among blocking and nonblocking assignments, combinational propagation, and concurrent blocks, so ad-hoc translations or simplifications can obscure race conditions and corner-case behaviors, causing the verified model to diverge from the source RTL. Delegating translation directly to synthesis tools or simulators does not close this gap either. Both are large, unverified software systems that provide no formal guarantees and remain susceptible to semantic corner-case discrepancies~\cite{loow2025simulation}. Conversely, reasoning directly over the event-driven scheduling model without a cycle-level abstraction is cumbersome, as its nondeterministic global event queue complicates deductive proofs and impedes modular reasoning.

To reconcile cycle-level reasoning with semantic fidelity, Choi et~al.~\cite{choi2025revamping} proposed a least-fixpoint cycle-level functional semantics in Rocq for deterministic synchronous designs and proved it equivalent to event-driven scheduling. While their formalization establishes this semantic foundation over a core, manually embedded Verilog syntax, its direct applicability to modern SystemVerilog designs remains limited.
Building on their semantics, we implement and open-source \cyclith, a tool that automatically imports a synchronous, two-state subset of SystemVerilog RTL into Rocq at the behavioral level and constructs kernel-certified, bit-precise cycle-level transition systems. Rather than lowering RTL to a synthesized netlist in an unverified pass, \cyclith separates compile-time elaboration from runtime concurrent semantics through a typed intermediate representation (IR), Typed IR. The frontend reuses the slang compiler~\cite{slang} for static elaboration to support off-the-shelf RTL while preserving procedural statements, concurrent hardware blocks, and module hierarchy. The backend is formalized in Rocq as Gallina definitions and mechanized proofs, evaluating static admission checks by reduction and certifying both the transition system and its equivalence to a formalized scheduling semantics directly over Typed IR. To support modular verification, external IP blocks, and cross-boundary combinational logic in hierarchical designs, \cyclith introduces selective flattening. Users can preserve or merge submodule boundaries on demand, with kernel-checked behavioral equivalence for RTL submodules and contract-based composition for external IP.

We evaluate \cyclith exhaustively on all 59 SystemVerilog modules from 5 open-source hardware repositories. Compared with existing automated tools, \cyclith maintains a clearly delimited TCB while achieving substantially higher automated import coverage.

\section{Background}\label{sec:background}

\subsection{Semantics for Synthesizable SystemVerilog}\label{subsec:bg:sv-std-semantics}

A synthesizable SystemVerilog module combines concurrent combinational blocks (\texttt{assign} and \texttt{always\_comb}), edge-triggered sequential blocks (\texttt{always\_ff}), and submodule instantiations. 
Inside procedural blocks, a blocking assignment (\texttt{=}) evaluates its right-hand side and updates its target before execution proceeds to the next statement. In contrast, a nonblocking assignment (\texttt{<=}) evaluates its right-hand side immediately but defers the write until later in the same logical instant.
To model hardware concurrency, IEEE~1800-2023~\cite{ieee1800-2023} executes all blocks as concurrent processes under an event-driven scheduler. The chain of circuit responses triggered by an external input change or an active clock edge occurs within a single logical instant called a \textit{time slot}. 
Synchronous RTL designs rely on a sample-first, update-together discipline so that register updates in one sequential block do not interfere with values sampled by another block at the same clock edge. For zero-delay synthesizable RTL, each time slot is organized into two ordered event regions: the Active region and the Nonblocking Assignment (NBA) region. The Active region processes clock events, continuous assignments, and blocking assignments in a nondeterministic order until no Active events remain. The scheduler then commits all deferred nonblocking updates queued in the NBA region. If those commits trigger further combinational evaluation, the scheduler returns to the Active region, repeating this loop until both regions are empty. Because events in the Active region may execute in any order, race-free designs rely on nonblocking assignments to isolate state updates across concurrent sequential blocks.

\subsection{Formal Semantics as a State-Transition System}\label{subsec:bg:sv-as-trans}

Choi et~al.~\cite{choi2025revamping} define a cycle-level functional semantics for deterministic synchronous SystemVerilog. Their formalization represents circuit signals as hierarchical state maps mirroring the module instantiation hierarchy, uniformly holding inputs $i$, outputs $o$, register states $s$, and sparse register updates $u$. Each module $m$ is abstracted as a modular state-transition function $T_m : \mathcal{I}_m \times \mathcal{R}_m \to \mathcal{R}_m \times \mathcal{O}_m$ mapping current inputs and register states to next-cycle register states and current-cycle outputs. When expressed via a sparse-update transition function $\delta_m : \mathcal{I}_m \times \mathcal{R}_m \to \mathcal{U}_m \times \mathcal{O}_m$ returning $(u, o) = \delta_m(i, s)$, the induced next-state transition is $T_m(i, s) = (s \uplus u, o)$, where $\uplus$ denotes right-biased recursive map override that overwrites matching keys on the left while preserving untouched subtrees.
Their semantics separates each clock cycle into two phases. Starting from the initial snapshot combining current inputs and register states ($i \uplus s$), it repeatedly evaluates combinational blocks and submodule outputs whose dependencies are ready. Wire bindings grow monotonically under the information-extension partial order $\sqsubseteq$, while sequential writes are accumulated in a separate pending register map. Assuming the circuit contains no combinational loops, this iteration converges to a finite-step least fixpoint that uniquely determines all wire values regardless of block scheduling order. Once combinational logic has settled, all pending register updates commit together at the clock edge. 

To justify this abstraction for foundational verification, Choi et~al.~\cite{choi2025revamping} formalize both the least-fixpoint semantics and the IEEE event-driven scheduler in Rocq and prove them equivalent. Every fixpoint cycle corresponds to one valid execution under the nondeterministic scheduler, and confluence ensures that every other valid schedule yields the same outputs and next register state.

\subsection{Frontend Compilation and slang}
\label{subsec:bg:slang}

SystemVerilog modules require frontend compilation before downstream tasks such as formal verification. After preprocessing and parsing the source text into an initial syntax tree, the core stage of frontend compilation is \textit{elaboration}.
First, SystemVerilog code rarely describes a fixed circuit directly. Designers instead use a parameterized, modular style built on compile-time constructs such as parameters, conditional and loop generate blocks, cross-file package imports, user-defined composite types, and implicit port connections. Elaboration statically evaluates these abstractions and instantiates the design as a concrete circuit with a fixed structure.
Second, elaboration performs strict type checking and static semantic completion. Following the context-dependent rules of the IEEE standard~\cite{ieee1800-2023}, it infers the exact bit width and signedness of every signal and expression and makes implicit conversions and bit-width extensions explicit. Together, these steps produce a structurally complete, explicitly typed, and statically unambiguous elaborated abstract syntax tree (AST).

SystemVerilog Language Services (slang)~\cite{slang} is an open-source SystemVerilog compiler frontend library.
In traditional open-source simulators and synthesis tools, frontend compilation is often tightly coupled with backend code generation or low-level netlist flattening. By contrast, slang focuses strictly on frontend compilation and is not bound to any specific execution or synthesis backend.
As a result, it outputs an elaborated AST that preserves the original module hierarchy and behavioral syntax constructs.
Several open-source EDA projects have adopted slang as a SystemVerilog frontend, including the CIRCT hardware compiler framework~\cite{eldridge2021mlir} via its slang-based Verilog frontend~\cite{circt-verilog-frontend} and the yosys-slang plugin for Yosys~\cite{wolf2013yosys}, which is now integrated into Yosys as \texttt{sv-elab}~\cite{yosys-slang}.

\section{\cyclith}\label{sec:cyclith}

\subsection{Overview}
\label{subsec:cyclith:overview}

\subsubsection{Coverage.}
Because the cycle-level semantics of \cyclith builds on the theoretical foundation of Choi et~al.~\cite{choi2025revamping}, its design coverage largely aligns with theirs. Leveraging slang for frontend elaboration and accounting for modern RTL practices, we further relax and specify this coverage in five respects:
\begin{enumerate}[label=\textbf{C\arabic*}, ref=C\arabic*]
  \item\label{cov:synth} \textbf{Synthesizable, latch-free.} Input designs must be synthesizable SystemVerilog RTL that can be completely elaborated by slang. Following Choi et~al., \cyclith does not model persistent latch state and expects combinational logic to be free of explicit and implicit latches.

  \item\label{cov:det} \textbf{Deterministic.} Designs must follow a race-free dataflow discipline that eliminates update races. Specifically, combinational logic written with \texttt{assign}, \texttt{always\_comb}, or \texttt{always @*} uses only blocking \texttt{=} assignments. Across all combinational blocks, sequential blocks, and submodule output connections, each bit of every signal has at most one driver. Choi et~al.\ follow classic coding guidelines~\cite{cummings2000nonblocking} and forbid mixing blocking (\texttt{=}) and nonblocking (\texttt{<=}) assignments in the same sequential block. However, modern SystemVerilog code frequently uses \texttt{=} inside \texttt{always\_ff} blocks to compute local intermediate values or update module-level variables before committing registers with \texttt{<=}. \cyclith therefore permits intra-block mixing, but it still prohibits blocking write-read races across distinct \texttt{always\_ff} blocks.

  \item\label{cov:clk} \textbf{Single-clock, single-edge.} State transitions of all registers must be coordinated by a single active edge of the same top-level global clock. Multiple clock domains, clock-domain crossings, dual-edge triggering, gated or divided clocks, and asynchronous resets are not supported. In addition, the datapath is not permitted to read or write the clock signal.

  \item\label{cov:twostate} \textbf{Two-state bit values.} \cyclith interprets supported four-state SystemVerilog declarations over a restricted two-state bit domain (\texttt{0}/\texttt{1}). Execution begins from explicit two-state register states and excludes tri-state behavior and runtime \texttt{X}/\texttt{Z} values, admitting static \texttt{?}/\texttt{Z} don't-care masks only in \texttt{casez} branch patterns. The single-driver discipline additionally removes any need to model multi-driver resolution. The unknown state \texttt{X} is excluded because of the well-known mismatch between simulation semantics and synthesized hardware behavior~\cite{turpin2003x}.

  \item\label{cov:func} \textbf{Stateless functions.} SystemVerilog \texttt{function} declarations are restricted to stateless, non-recursive functions with \texttt{automatic} lifetime. They evaluate pure combinational logic and pass all arguments strictly by value rather than by \texttt{output}, \texttt{inout}, or \texttt{ref}. They contain no \texttt{static} local state, no nonblocking assignments, and no direct access to mutable instance signals. They may still read resolved compile-time constants.
\end{enumerate}

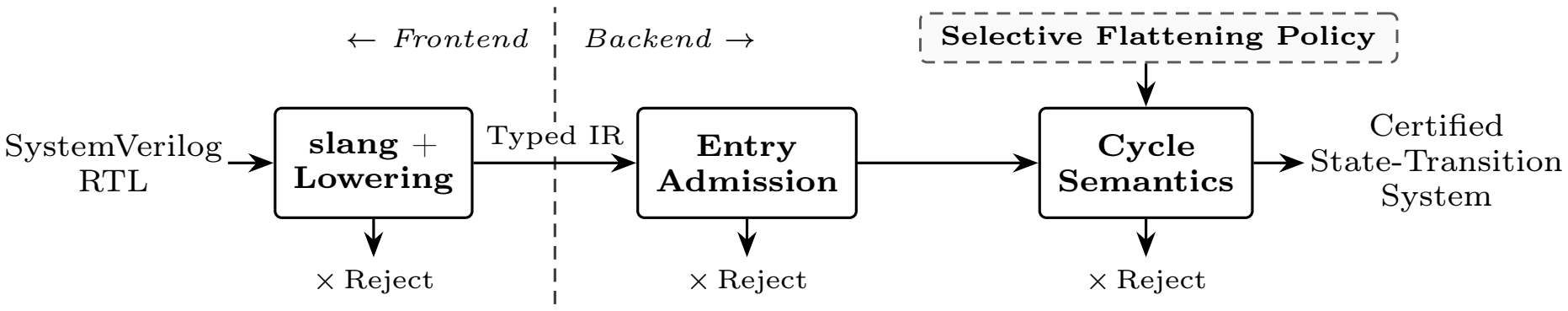
\begin{figure}[t]
\centering
\begin{tikzpicture}[
  font=\rmfamily\scriptsize,
  >=Stealth,
  stage/.style={
    draw=black, line width=0.6pt, fill=white, rounded corners=1.5pt,
    align=center, minimum height=0.86cm, inner xsep=4pt, inner ysep=2.5pt,
    font=\rmfamily\fontsize{6.6}{7.8}\selectfont
  },
  sidein/.style={
    draw=black!65, line width=0.55pt, densely dashed, fill=black!2,
    rounded corners=1.5pt, align=center, inner xsep=4.5pt, inner ysep=2.8pt,
    font=\rmfamily\fontsize{6.3}{7.2}\selectfont
  },
  arr/.style={->, line width=0.6pt, draw=black},
  rej/.style={font=\rmfamily\fontsize{6.2}{7.2}\selectfont, inner sep=1pt}
]

\node[align=center, inner sep=1pt, font=\rmfamily\fontsize{6.6}{7.8}\selectfont] (in)
  {SystemVerilog\\RTL};

\node[stage, minimum width=1.44cm, right=0.36cm of in] (fe)
  {\textbf{slang} +\\\textbf{Lowering}};

\node[stage, minimum width=1.52cm, right=1.28cm of fe] (adm)
  {\textbf{Entry}\\\textbf{Admission}};

\node[stage, minimum width=1.64cm, right=1.42cm of adm] (sem)
  {\textbf{Cycle}\\\textbf{Semantics}};

\node[align=center, inner sep=1pt, font=\rmfamily\fontsize{6.6}{7.8}\selectfont,
      right=0.40cm of sem] (out)
  {Certified\\State-Transition\\System};

\node[sidein, above=0.34cm of sem, xshift=0.1cm] (sf)
  {\textbf{Selective Flattening Policy}};

\draw[arr] (fe.south) -- ([yshift=-0.30cm]fe.south)
  node[below=1.5pt, rej] (rej1) {$\times$\,Reject};
\draw[arr] (adm.south) -- ([yshift=-0.30cm]adm.south)
  node[below=1.5pt, rej] (rej2) {$\times$\,Reject};
\draw[arr] (sem.south) -- ([yshift=-0.30cm]sem.south)
  node[below=1.5pt, rej] (rej3) {$\times$\,Reject};

\coordinate (bnd) at ($(fe.east)!0.5!(adm.west)$);
\draw[densely dashed, line width=0.6pt, black!75]
  ([yshift=-0.04cm]bnd |- rej1.south) -- ([yshift=0.04cm]bnd |- sf.north);
\node[anchor=east, font=\rmfamily\fontsize{6.1}{7.0}\selectfont\itshape]
  at ([xshift=-0.10cm]bnd |- sf.center) {$\leftarrow$ Frontend};
\node[anchor=west, font=\rmfamily\fontsize{6.1}{7.0}\selectfont\itshape]
  at ([xshift=0.10cm]bnd |- sf.center) {Backend  $\rightarrow$};

\draw[arr] (in.east) -- (fe.west);
\draw[arr] (fe.east) -- (adm.west);
\node[fill=white, inner xsep=2pt, inner ysep=0.8pt,
      font=\rmfamily\fontsize{6.0}{6.9}\selectfont]
  at ([yshift=0.20cm]bnd) {Typed IR};
\draw[arr] (adm.east) -- (sem.west);
\draw[arr] (sem.east) -- (out.west);

\draw[arr] (sem.north |- sf.south) -- (sem.north);

\end{tikzpicture}
\caption{Overall architecture and translation workflow of \cyclith.}
\label{fig:architecture}
\end{figure}

Figure~\ref{fig:architecture} shows the overall architecture of \cyclith. 
The pipeline separates frontend compilation from backend semantics along Typed IR. In the frontend, \cyclith invokes slang to elaborate the input into a hierarchy-preserving AST and lowers it into Typed IR at the behavioral level. In the backend, \cyclith operates entirely in Rocq over Typed IR, defining cycle-level behavior in Gallina and certifying the resulting state-transition system.

\subsubsection{Rejection \& Certification.}
To enforce \sref{cov:synth}--\sref{cov:func} without admitting silent false positives, \cyclith adopts a fail-closed, three-stage rejection architecture corresponding to the three rejection exits in Figure~\ref{fig:architecture}. First, the frontend rejects designs that fail SystemVerilog elaboration or rely on constructs outside the Typed IR grammar. Second, Gallina entry admission checks structural, concurrency, clock-domain, and function constraints statically over Typed IR by reduction before assigning any semantics. Third, the executable cycle semantics catches path- and data-dependent violations that are not decided by static admission and aborts fixpoint evaluation.

Certification proceeds at two levels. At the first level, \cyclith automatically constructs an executable fixpoint evaluator for every admitted design and certifies it with \texttt{rocq check}. Its output is guarded by an explicit result wrapper that separates converged cycle results from two distinct non-converged outcomes. The first captures design-level violations such as missing bindings and runtime faults. The second reflects evaluator bound exhaustion when the configured finite iteration or step bounds are too small to finish. Whenever a cycle converges, this automatic certificate guarantees that the resulting outputs and register updates preserve declared shapes and agree with the cycle-level semantics. Deductive reasoning in Rocq can already proceed directly on this automated model under the protection of the result wrapper. In addition, \cyclith provides a second-level certificate for users who wish to eliminate the result wrapper during downstream deductive reasoning. When a user supplies an explicit domain precondition $\mathsf{Pre}$ together with any preserved-submodule contracts and establishes convergence across $\mathsf{Pre}$ under the configured bounds, a generic theorem mechanized in Rocq removes the wrapper. The resulting total transition system guarantees valid, semantically faithful outputs and register updates for every admissible input and state.

\subsubsection{Selective Flattening.}
In hierarchical multi-module designs, constructing a state-transition system typically follows two conventional views, each with its own limitations. First, the \textit{flat view} flattens all submodules of a design into a single monolithic transition system and resolves all signal dependencies jointly. However, it erases module boundaries and prevents the modular abstraction and reuse required for large-scale verification. Moreover, designs often include external IP blocks or simulation stubs. Because such modules lack synthesizable RTL implementations, they cannot be flattened like ordinary modules. Second, the \textit{module-level view} strictly preserves every submodule boundary and encapsulates each submodule as an independent transition system that interacts through its ports. However, this view is unsuitable in common engineering scenarios where interleaved combinational dependencies cross the boundary between a parent module and a submodule. For example, in a handshake protocol, the parent module may need to read one output signal from a submodule before computing another input signal to send back to that submodule.
To address these limitations, \cyclith introduces \textit{selective flattening} to control module boundary preservation on demand. For any non-root submodule in the module instantiation tree, one of two options can be selected independently. Flattening merges its combinational logic and registers into the parent transition system for joint evaluation. Preserving its boundary keeps it as an independent transition system that interacts with its parent only through its port interface. For RTL-backed submodules satisfying their boundary contracts, we formally prove in Rocq that preserving or flattening module boundaries yields identical top-level outputs and isomorphic register updates. External IP blocks and simulation stubs are composed relative to their specified boundary contracts.

\subsubsection{Trust Boundary.}
In the end-to-end pipeline of \cyclith, slang elaboration and our lowering pass from the elaborated AST to Typed IR form an unverified frontend within the TCB. 
From Typed IR onward, all admission checks, semantic definitions, and certification proofs are formalized in Rocq and checked with \texttt{rocq check}.

The remainder of this section details each component of \cyclith. Section~\ref{subsec:cyclith:typed-ir} formalizes Typed IR, Section~\ref{subsec:cyclith:sem} defines the cycle-level semantics, and Sections~\ref{subsec:cyclith:rejection} and~\ref{subsec:cyclith:cert} present the three-stage rejection architecture and two-level certification. Section~\ref{subsec:cyclith:sel-flatten} then formalizes selective flattening, and Section~\ref{sec:tcb-discuss} discusses the TCB.

\subsection{Typed IR}
\label{subsec:cyclith:typed-ir}

Typed IR preserves elaborated procedural statements, concurrent blocks, and module hierarchy at the behavioral level without lowering designs into synthesized netlists. Formally, it represents an input design $d$ as a 4-tuple consisting of an instantiation tree, a collection of parent-child port connections, a set of global helper functions, and a collection of per-instance internal records:
\begin{equation}\label{eq:typed-design}
  d \;=\; \bigl(T,\; \{\beta_{v,v'}\}_{(v, v') \in E},\; \mathcal{F},\; \{\mu_v\}_{v \in V}\bigr),
  \qquad
  T = (V, E, r)
\end{equation}
Because elaboration terminates with a finite collection of concrete module instances rooted at a unique top-level instance $r \in V$, the instantiation hierarchy $T = (V, E, r)$ forms a finite rooted tree in which parameterized recursive module definitions are permitted provided that elaboration terminates. Multiple instantiations of the same module definition correspond to distinct nodes in $V$, and external IP blocks or simulation stubs lacking RTL implementations are retained as leaf instances. For each parent-child instantiation edge $(v, v') \in E$, the set $\beta_{v,v'}$ records bidirectional port connections between $v$ and $v'$, with the parent sides of input and output connections given by an expression $e$ and a write target $\ell$, respectively. Because all accepted SystemVerilog \texttt{function} definitions are stateless combinational helper functions (\sref{cov:func}), the frontend resolves compile-time constants via slang and hoists all used functions into the globally shared set $\mathcal{F}$.

Each instance $v \in V$ has an internal record $\mu_v = (\Pi_v, L_v, B_v)$ comprising its typed input and output ports $\Pi_v$, local signal declarations $L_v$, and concurrent hardware blocks $B_v$. Because SystemVerilog permits declaring both combinational wires and registers uniformly with \texttt{logic}, Typed IR collects all non-port signals uniformly into $L_v$ and infers whether each bit is combinational or sequential from its drivers in $B_v$. External IP blocks and simulation stubs populate $\Pi_v$ solely from their port declarations and leave $L_v = \emptyset$ and $B_v = \emptyset$.

All signals carry two-state types $\tau$ structured into packed and unpacked categories:
\begin{equation}\label{eq:types}
\begin{aligned}
  \tau_p &::=\; \texttt{bits}(w, \sigma)
    \;\mid\; \texttt{struct}\bigl((m{:}\tau_p)^+,\; \sigma\bigr)
    \;\mid\; \texttt{packed}(\tau_p, n, \sigma) \\
  \tau &::=\; \tau_p
    \;\mid\; \texttt{unpacked}(\tau, n)
\end{aligned}
\end{equation}
Here $w, n \in \mathbb{N}^+$ denote positive bit width and fixed array length, $m$ ranges over field identifiers, and $\sigma \in \{\mathsf{signed}, \mathsf{unsigned}\}$ records the signedness resolved by slang during elaboration. Packed types $\tau_p$ occupy a contiguous bit layout with elaborated signedness $\sigma$ (covering fixed-width bit-vectors, packed structures, and fixed-length packed arrays), whereas general types $\tau$ add fixed-length unpacked arrays accessed by element indexing. During elaboration, \texttt{enum} and \texttt{typedef} aliases lower to their underlying packed types, and implicit, propagated, and explicit conversions lower into expression-level $\texttt{cast}_\tau$ annotations.

The syntax of hardware blocks $b \in B_v$, helper functions $f \in \mathcal{F}$, and procedural statements $\mathit{st}$ in $\mathsf{TypedIR}$ is:
\begin{equation}\label{eq:blocks-stmts}
\begin{aligned}
  b &::=\; \texttt{assign}\; \ell = e
    \;\mid\; \texttt{always\_comb}\; \mathit{st}^*
    \;\mid\; \texttt{always\_ff}\; (\mathrm{edge}\; y)^+\; \mathit{st}^*
    \;\mid\; b_{\mathrm{init}} \\
  f &::=\; \texttt{fun}\; g\bigl((x{:}\tau)^*\bigr) : \tau\; \mathit{st}^* \\
  \mathit{st} &::=\; \ell = e
    \;\mid\; \ell \mathrel{\texttt{<=}} e
    \;\mid\; \texttt{var}\; x{:}\tau
    \;\mid\; \mathit{st}_{\mathrm{ctrl}}
\end{aligned}
\end{equation}
Under stateless functions (\sref{cov:func}) and steady-state synchronous cycle semantics without time-0 evaluation, Typed IR normalizes all combinational and sequential \texttt{always} blocks to \texttt{always\_comb} and \texttt{always\_ff}. Here $b_{\mathrm{init}}$ denotes non-synchronous initialization items (\texttt{initial} blocks and declaration initializers), and $(\mathrm{edge}\; y)^+$ denotes a non-empty list of edge triggers with $\mathrm{edge} \in \{\texttt{posedge}, \texttt{negedge}\}$. Each function $f \in \mathcal{F}$ pairs a name $g$, typed formal parameters, and a return type with a statement body $\mathit{st}^*$. The control-flow forms $\mathit{st}_{\mathrm{ctrl}}$ cover conditionals (\texttt{if}/\texttt{else} and \texttt{case}/\texttt{casez}, admitting static \texttt{?}/\texttt{Z} don't-care masks in \texttt{casez} branch patterns), bounded loops (\texttt{for}, \texttt{foreach}, and \texttt{repeat}), and function \texttt{return} statements. Temporary local variables with \texttt{automatic} lifetime are represented by $\texttt{var}\; x{:}\tau$ scoped to a single block or function execution, whereas block-local variables carrying the IEEE~1800-2023 default \texttt{static} lifetime are lowered as persistent local signals in $L_v$.

Typed IR explicitly separates writable l-values $\ell$ from read-only, side-effect-free typed expressions $e$. Both support signal references, struct field selections, array indexing, constant and indexed part-selects, and concatenations, while expressions $e$ additionally include typed constants, unary, binary, and ternary operators, explicit $\texttt{cast}_\tau(e)$ annotations, and calls $g(e^*)$ to functions in $\mathcal{F}$.

\subsection{Cycle-Level Semantics}
\label{subsec:cyclith:sem}

\cyclith builds directly on the least-fixpoint semantics and hierarchical state-map representation of Choi et~al.~\cite{choi2025revamping} (Section~\ref{subsec:bg:sv-as-trans}). Below, we present the semantic extensions of \cyclith for Typed IR values, bit-level two-phase execution, and mixed sequential assignments on admitted designs.

\subsubsection{Value Representation.}
To uniformly represent the four type categories in~\eqref{eq:types}, \cyclith separates the physical representation of data from its operational interpretation.
Bit width and storage layout are physical properties reflected directly in runtime values, distinguishing contiguous packed bit layouts from unpacked element arrays. All packed types (\texttt{bits}, \texttt{struct}, and \texttt{packed}) are uniformly represented as signless fixed-width bit-vectors $(w, b)$, where $w \in \mathbb{N}^+$ is a positive integer width and $b$ is a raw sequence of $w$ bits. Fixed-length \texttt{unpacked} arrays are recursively represented as finite lists of values $[v_0, \dots, v_{n-1}]$. Each read or write therefore checks only that the physical bit width and array shape match. In contrast, signedness is an operational interpretation applied during evaluation and may change through implicit rules or explicit casts such as \texttt{\$signed} and \texttt{\$unsigned}. Because slang resolves these interpretations during elaboration and records them in the type annotations and explicit $\texttt{cast}_\tau$ nodes of Typed IR, signedness does not need to be attached to runtime values.

During combinational settling, each runtime value is paired with a layout-isomorphic known-bit mask, tracked per bit for packed values and per element for unpacked arrays. Partial bit-slice and element writes therefore increase definedness monotonically without pre-binding unwritten bits. Across clock cycles, only bit slices driven by \texttt{always\_ff} blocks are persistent. In the initial snapshot $S_0 = i \uplus s$, only root inputs and register-owned bits of $s$ start marked known. Combinational bits, including combinational slices of mixed-driven signals, start unknown and must be driven before being read.

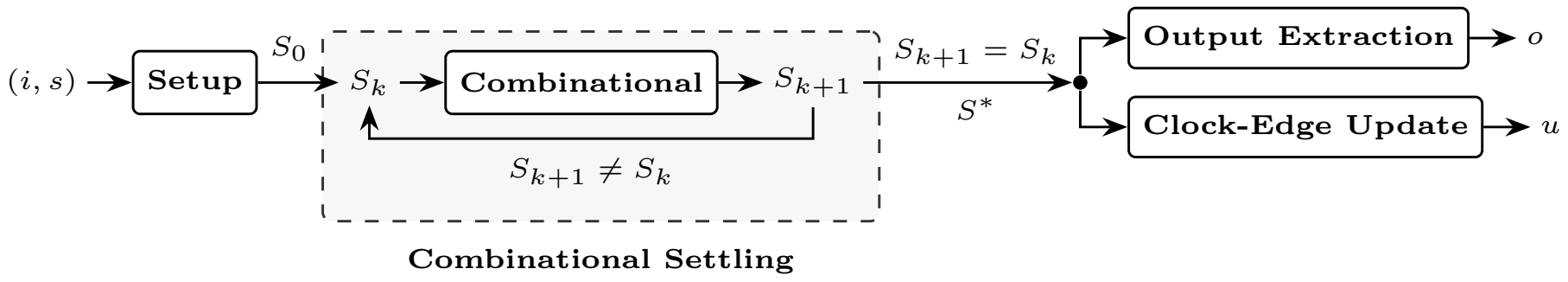
\begin{figure}[t]
\centering
\begin{tikzpicture}[
  font=\rmfamily\fontsize{6.4}{7.4}\selectfont,
  >=Stealth,
  stage/.style={
    draw=black, line width=0.55pt, fill=white, rounded corners=1.5pt,
    align=center, inner xsep=3pt, inner ysep=2.5pt
  },
  subbox/.style={
    draw=black, line width=0.55pt, fill=white, rounded corners=1.5pt,
    align=center, inner xsep=3pt, inner ysep=2.5pt
  },
  arr/.style={->, line width=0.55pt, draw=black},
  lbl/.style={font=\rmfamily\fontsize{5.8}{6.8}\selectfont}
]

\node[inner sep=2pt] (sk) at (0, 0) {$S_k$};
\node[subbox, minimum height=0.48cm, right=0.34cm of sk] (step)
  {\textbf{Combinational}};
\node[inner sep=2pt, right=0.34cm of step] (sk1) {$S_{k+1}$};

\draw[arr] (sk1.south) -- ++(0, -0.24) coordinate (loopR)
  -| (sk.south);
\node[lbl, below=1pt] (looplbl) at ($(sk.south |- loopR)!0.5!(loopR)$)
  {$S_{k+1} \neq S_k$};

\begin{pgfonlayer}{background}
\node[draw=black!80, dashed, line width=0.55pt, fill=black!3, rounded corners=2pt,
      fit=(sk)(step)(sk1)(looplbl), inner xsep=3.5pt, inner ysep=4pt] (settlebox) {};
\end{pgfonlayer}
\node[lbl, below=2.5pt of settlebox.south] {\textbf{Combinational Settling}};

\draw[arr] (sk.east) -- (step.west);
\draw[arr] (step.east) -- (sk1.west);

\node[stage, minimum height=0.48cm, left=0.62cm of sk] (load)
  {\textbf{Setup}};
\node[inner sep=2pt, left=0.34cm of load] (inp) {$(i, s)$};
\draw[arr] (inp.east) -- (load.west);
\draw[arr] (load.east) -- (sk.west);
\node[lbl, above=1.5pt] at ($(load.east)!0.5!(settlebox.west |- load.east)$) {$S_0$};

\node[circle, fill=black, inner sep=1.1pt, right=1.60cm of sk1] (fork) {};
\draw[arr] (sk1.east) -- (fork.west);
\coordinate (convMid) at ($(settlebox.east |- fork)!0.5!(fork.west)$);
\node[lbl, inner xsep=1.5pt, inner ysep=1pt, anchor=south]
  at ([yshift=2pt]convMid) {$S_{k+1} = S_k$};
\node[lbl, inner xsep=1.5pt, inner ysep=1pt, anchor=north]
  at ([yshift=-2pt]convMid) {$S^*$};

\node[subbox, minimum width=2.15cm, minimum height=0.46cm,
      right=0.30cm of fork, yshift=0.34cm] (outs)
  {\textbf{Output Extraction}};
\node[subbox, minimum width=2.15cm, minimum height=0.46cm,
      right=0.30cm of fork, yshift=-0.34cm] (edge)
  {\textbf{Clock-Edge Update}};

\draw[arr] (fork.north) |- (outs.west);
\draw[arr] (fork.south) |- (edge.west);

\node[inner sep=2pt, right=0.36cm of outs] (outo) {$o$};
\node[inner sep=2pt, right=0.36cm of edge] (outu) {$u$};
\draw[arr] (outs.east) -- (outo.west);
\draw[arr] (edge.east) -- (outu.west);

\end{tikzpicture}
\caption{Two-phase single-cycle execution and least-fixpoint combinational
settling in \cyclith.}
\label{fig:cycle-exec}
\end{figure}

\subsubsection{Two-Phase Cycle Execution.}
Figure~\ref{fig:cycle-exec} illustrates the single-cycle execution workflow of \cyclith. Starting from the initial snapshot $S_0 = i \uplus s$, \cyclith explicitly splits single-cycle execution into two phases.
In the first phase, \textit{Combinational Settling}, each round evaluates all combinational units against the same prior snapshot $S_k$, covering \texttt{assign} continuous assignments, \texttt{always\_comb} blocks, and parent-child port connections $\beta_{v,v'}$. Intermediate blocking writes stay local to a unit's evaluation, and a unit publishes its final write effects to $S_{k+1}$ only when it completes without reading unknown bits. Unresolved control flow therefore never exposes provisional values, guaranteeing monotonic growth $S_k \sqsubseteq S_{k+1}$. In addition, once all non-clock inputs of a preserved-boundary submodule are resolved, its atomic port interface is invoked during this phase to propagate its outputs and stage its sparse register update (Section~\ref{subsec:cyclith:sel-flatten}).
Settling succeeds only when the snapshot stabilizes ($S_{k+1} = S_k$) with every combinational unit completed and every top-level output port fully known, yielding an order-independent pre-edge snapshot $S^*$.
Execution then forks into two parallel branches. \textit{Output Extraction} reads the top-level output ports directly from $S^*$ with full known masks and verified shapes ($\mathsf{OutputFit}(o)$) to construct $o$. \textit{Clock-Edge Update} executes all parent \texttt{always\_ff} blocks on the frozen snapshot $S^*$ and commits their updates together with the staged sparse updates from preserved-boundary submodules to produce $u$.

\subsubsection{Mixed-Assignment Evaluation and Clock-Edge Determinism.}
\cyclith{} permits mixed blocking (\texttt{=}) and nonblocking (\texttt{<=}) assignments within \texttt{always\_ff} blocks (\sref{cov:det}). Both combinational settling and clock-edge updates share the same intra-block evaluator.
During block execution, a local environment $\eta$ holds the instance's signal values from the current snapshot together with temporary \texttt{var} variables, and two ordered logs $\omega_{\mathrm{blk}}$ and $\omega_{\mathrm{nb}}$ record blocking writes to instance signals and deferred nonblocking writes $(a, v)$, respectively.
We write $\langle \mathit{st},\; \eta \rangle \Downarrow (\eta',\; \omega_{\mathrm{blk}},\; \omega_{\mathrm{nb}})$ when executing a statement or statement sequence $\mathit{st}$ under $\eta$ produces an updated environment $\eta'$ and write logs $\omega_{\mathrm{blk}}$ and $\omega_{\mathrm{nb}}$.
Under $\eta$, let expression $e$ evaluate to value $v$ according to the type annotations and $\texttt{cast}_\tau$ nodes of Typed IR, and let left-hand side $\ell$ resolve to a concrete signal and bit-range location $a$. The core rules for blocking assignment, nonblocking assignment, and sequential composition are:
\begin{equation}\label{eq:stmt-eval}
\begin{aligned}
  \langle \ell = e,\; \eta \rangle
    &\Downarrow \bigl(\eta[a \mapsto v],\; [(a, v)],\; []\bigr)
    \quad (\text{instance signal}), \\
  \langle \ell = e,\; \eta \rangle
    &\Downarrow \bigl(\eta[a \mapsto v],\; [],\; []\bigr)
    \quad (\text{local \texttt{var}}), \\
  \langle \ell \mathrel{\texttt{<=}} e,\; \eta \rangle
    &\Downarrow \bigl(\eta,\; [],\; [(a, v)]\bigr), \\
  \langle \mathit{st}_1;\, \mathit{st}_2,\; \eta \rangle
    &\Downarrow \bigl(\eta_2,\; \omega_{\mathrm{blk},1} \mathbin{+\!+} \omega_{\mathrm{blk},2},\;
      \omega_{\mathrm{nb},1} \mathbin{+\!+} \omega_{\mathrm{nb},2}\bigr), \\
    &\quad \text{if }
    \langle \mathit{st}_1,\; \eta \rangle \Downarrow (\eta_1,\; \omega_{\mathrm{blk},1},\; \omega_{\mathrm{nb},1}) \\
    &\quad \text{and }
    \langle \mathit{st}_2,\; \eta_1 \rangle \Downarrow (\eta_2,\; \omega_{\mathrm{blk},2},\; \omega_{\mathrm{nb},2})
\end{aligned}
\end{equation}
Conditional branches and bounded loops propagate $\eta$ and concatenate both logs componentwise via $\mathbin{+\!+}$. A \texttt{return} statement inside a stateless function immediately short-circuits the remainder of the function body and returns its value.
During combinational settling, $\omega_{\mathrm{nb}}$ is always empty because \texttt{<=} is disallowed in \texttt{always\_comb} blocks. Within each \texttt{always\_ff} block, \texttt{=} updates $\eta$ immediately for subsequent intra-block reads, \texttt{<=} leaves $\eta$ unchanged, and logged writes apply in program order (last-write-wins) with $\omega_{\mathrm{blk}}$ committed before $\omega_{\mathrm{nb}}$.

Allowing \texttt{=} inside \texttt{always\_ff} blocks can create read-write races across distinct sequential blocks. Entry admission statically enforces disjoint write bit ranges across \texttt{always\_ff} blocks and prohibits cross-edge blocking write-read races (\sref{cov:det}, Section~\ref{subsec:cyclith:rejection}). Consequently, the Gallina clock-edge evaluator executes each \texttt{always\_ff} block independently on the frozen pre-edge snapshot $S^*$ and commits their disjoint updates canonically, with block-order permutation invariance mechanized in Rocq.
To connect this cycle-level semantics to IEEE~1800-2023~\cite{ieee1800-2023}, we formalize a process-atomic two-region scheduling model with Active and NBA regions in Rocq. Each cycle comprises a pre-edge input time slot that settles combinational outputs $o$ before the clock edge, followed by a clock-edge time slot in which each triggered \texttt{always\_ff} block runs atomically to completion without interleaving combinational evaluations between its procedural statements, applying blocking writes in the Active region and queueing nonblocking updates for the NBA region. Under entry admission (\sref{cov:det}), which rules out cross-block blocking write-read races, we mechanize proofs of observational confluence and simulation equivalence in Rocq between this process-atomic two-region model and the two-phase cycle-level semantics of \cyclith, including mixed \texttt{=} and \texttt{<=} assignments in \texttt{always\_ff}. Together with order-independent combinational settling, the resulting fuel-independent single-cycle relation $\mathsf{Cycle}(i, s, u, o)$ is deterministic: whenever a successful execution exists for $(i, s)$, it uniquely determines $(u, o)$.

\subsection{Rejection}
\label{subsec:cyclith:rejection}

To enforce \sref{cov:synth}--\sref{cov:func} without silent false positives, \cyclith partitions rejection across the three exits of Figure~\ref{fig:architecture}: frontend elaboration and lowering, static entry admission in Rocq, and dynamic cycle rejection during cycle evaluation. 

\subsubsection{Frontend Rejection.}
In the first stage, slang rejects syntactically invalid SystemVerilog, unresolved module, package, or parameter references, and hierarchy or constant expressions that fail elaboration. The Typed IR lowering pass then rejects constructs outside the $\mathsf{TypedIR}$ grammar (Section~\ref{subsec:cyclith:typed-ir}), including unsupported system tasks, \texttt{inout} ports, delay or general event controls beyond clocked edges, runtime four-state literals outside \texttt{casez} don't-care masks (\sref{cov:twostate}), and non-representable aggregate types. Constructs whose exclusion belongs to the semantic admission boundary, namely \texttt{initial} blocks, declaration initializers ($b_{\mathrm{init}}$), and multi-event \texttt{always\_ff} trigger lists, are intentionally retained in $\mathsf{TypedIR}$ so that verified Gallina decision procedures reject them in Rocq rather than relying on unverified frontend filtering.

\subsubsection{Static Entry Admission.}
In the second stage, entry admission verifies structural static conditions over a design $d \in \mathsf{TypedIR}$ in Rocq by computational reflection, establishing the conjunction $\mathsf{StaticValid}(d)$ that refines $\mathsf{TypedIR}$ into the admitted executable subset $\mathsf{AdmittedIR} = \{\, d : \mathsf{TypedIR} \mid \mathsf{StaticValid}(d) \,\}$. For each formal predicate $P_k$, we implement a computable decision procedure $\mathsf{chk}_k$ as a Gallina definition and mechanize a one-time soundness theorem $\forall d,\; \mathsf{chk}_k(d) = \mathsf{ok} \implies P_k(d)$ in Rocq. Consequently, for any concrete imported design $d$, each decision procedure is evaluated by reduction and combined with the soundness theorem to produce a proof checked with \texttt{rocq check}, requiring no per-design manual effort.
Moreover, these checks enforce conservative sufficient conditions of the form $\mathsf{Check}(d) \implies \mathsf{Constraint}(d)$. Passing a check guarantees that the constraint holds. For these statically checked constraints, designs that comply only at runtime are conservatively rejected to keep admission purely syntactic and tractable. For example, entry admission rejects circuits with dynamic array indices whose accesses happen not to overlap at runtime.
By contrast, path- and data-dependent properties such as combinational loops and undriven combinational assignments demanded during execution are deferred to dynamic cycle rejection below. Specifically, entry admission checks four groups of static conditions:
\begin{itemize}
  \item \textbf{\sref{cov:synth}, \sref{cov:twostate}.}
    $T = (V, E, r)$ forms a finite, acyclic instantiation tree rooted at the unique top-level instance $r$. The design contains no \texttt{initial} blocks or declaration initializers ($b_{\mathrm{init}}$), and input ports are never written. All signal, port, and function references resolve within $d$, and every expression $e$, write target $\ell$, and port connection $\beta_{v,v'}$ satisfies structural bit-width and array-shape conformance for the two-state types in~\eqref{eq:types}.

  \item \textbf{\sref{cov:det}.}
    No \texttt{always\_comb} block contains nonblocking assignments $\ell \mathrel{\texttt{<=}} e$. Block writes in each $B_v$ and output connections in each $\beta_{v,v'}$ are conservatively over-approximated as static half-open LSB-indexed bit intervals $(x, [a, b))$ (with $0 \le a < b \le w$), and the bit intervals of any two distinct drivers must be disjoint. Furthermore, for any two distinct \texttt{always\_ff} blocks, the reflexive-transitive static forward reachability closure, including direct reads, of the first block's blocking-write bit intervals through combinational logic and $\beta_{v,v'}$ must be disjoint from the second block's read bit intervals.

  \item \textbf{\sref{cov:clk}.}
    Purely combinational designs require no clock. Otherwise, all \texttt{always\_ff} blocks have a single explicit edge-triggered event.

  \item \textbf{\sref{cov:func}.}
    Every function in $\mathcal{F}$ has an automatic lifetime, takes only pass-by-value input arguments, contains no \texttt{static} local state or nonblocking assignments $\ell \mathrel{\texttt{<=}} e$, and does not directly read or write module-instance signals. Statements of the form \texttt{return}\;$e$ appear only inside functions in $\mathcal{F}$. There exists a ranking function $\rho : \mathcal{F} \to \mathbb{N}$ such that every call edge $f \to g$ in the static call graph satisfies $\rho(g) < \rho(f)$.
\end{itemize}

We detail the single-clock domain check corresponding to \sref{cov:clk}. Purely combinational designs require no clock. For sequential designs, the clock remains an ordinary one-bit signal in Typed IR that propagates downward through module port connections $\beta_{v,v'}$ and serves as a trigger signal for each \texttt{always\_ff} block. However, in the cycle-level model of Section~\ref{subsec:bg:sv-as-trans}, \cyclith{} abstracts the circuit into cycle-driven execution. The physical clock is removed from data inputs and combinational evaluation, and each \texttt{always\_ff} block triggers exactly once at every cycle boundary.
To ensure that this abstraction is equivalent to the original circuit, entry admission infers or validates a top-level one-bit clock input port $c_0$ belonging to the root instance $r$ (written $c_{0,r}$) and an active edge $\mathrm{edge} \in \{\texttt{posedge}, \texttt{negedge}\}$. It then verifies that the entire design is driven by a single clock originating from $c_{0,r}$ and that the clock never participates in data computation.
Specifically, let $x_v$ denote a one-bit signal in a parent instance $v$ and $y_{v'}$ denote a one-bit input port in a child instance $v'$. Write $(x_v \to y_{v'}) \in \beta_{v,v'}$ when the port connections $\beta_{v,v'}$ wire $x_v$ directly to $y_{v'}$ without intervening logic. The single-step one-bit direct-routing relation is then defined as:
\begin{equation}\label{eq:clock-routing}
  x_v \to_{\mathrm{route}} y_{v'}
  \;\iff\;
  (v, v') \in E \;\land\; (x_v \to y_{v'}) \in \beta_{v,v'}
\end{equation}
Let $\to_{\mathrm{route}}^*$ denote the reflexive transitive closure of $\to_{\mathrm{route}}$. Starting from the top-level clock port $c_{0,r}$, we define the clock signal set $C = \{ y_{v'} \mid c_{0,r} \to_{\mathrm{route}}^* y_{v'} \}$, which consists of all signals reachable from $c_{0,r}$ through direct one-bit port connections. Gated, divided, or combinational-alias clocks pass through logic and are therefore excluded from $C$. Based on this set, a valid single-clock domain must satisfy two conditions. The first condition is \textbf{uniform triggering}. Every sequential block $\texttt{always\_ff}\;(\mathrm{edge}'\; y)^+\; \mathit{st}^* \in B_v$ in any instance $v \in V$ must contain a single trigger event satisfying $\mathrm{edge}' = \mathrm{edge}$ and $y_v \in C$. This excludes multiple clocks, dual-edge triggers, gated or divided clocks, and asynchronous resets. The second condition is \textbf{data isolation}. No signal in $C$ may appear as a write target $\ell$ in any hardware block $B_v$ or output connection $\beta_{v,v'}$, nor may it appear as data in any expression $e$, array index, or function body, except in direct routing connections to submodule ports in $C$. Direct routing also tracks unused one-bit clock input pins connected to purely combinational submodules so they are excluded uniformly from data inputs. Together, these conditions ensure that $C$ can be removed from runtime data signals and that execution can be soundly lifted to the cycle-driven model.

\subsubsection{Dynamic Cycle Rejection.}
The third stage catches two classes of design-level violations that depend on runtime control flow and signal values. Because such properties are expensive to establish statically in general, they are not decided by static entry admission and are instead checked dynamically during Gallina cycle evaluation. First, \textit{combinational non-convergence and missing bindings} arise when combinational settling stalls ($S_{k+1} = S_k$) while some combinational unit still reads an unbound signal or some top-level output remains unbound, catching combinational loops as well as implicit latches and undriven combinational assignments demanded on the active path (\sref{cov:synth}), or when an \texttt{always\_ff} block reads an undriven signal during clock-edge update. Second, \textit{data-dependent runtime faults} arise when intra-block evaluation encounters dynamic semantic errors such as division by zero, out-of-bounds array or bit-slice indexing, or overlapping bit writes in dynamic left-hand-side concatenations. Unlike frontend rejection and static entry admission, which reject a design wholesale before semantics, dynamic cycle rejection depends on concrete inputs and register states $(i, s)$ and is exposed explicitly by the bounded evaluator's result wrapper in Section~\ref{subsec:cyclith:cert}.

\subsection{Certification}
\label{subsec:cyclith:cert}
To obtain a structurally recursive and directly executable evaluator in Rocq, \cyclith{} bounds the cycle evaluator with a fixed settling-round limit $n$ and evaluation-step (fuel) limit $h$ covering nested statements and bounded loops. Write $\mathsf{Eval}_{n,h} : \mathcal{I} \times \mathcal{R} \to \mathsf{Result}(\mathcal{U} \times \mathcal{O})$ for this bounded evaluator over raw hierarchical state-map carriers $\mathcal{I}, \mathcal{R}, \mathcal{U}, \mathcal{O}$ (which include the empty map $\emptyset$), whose explicit result wrapper distinguishes five constructors grouped into three categories (successful convergence, semantic or shape rejection, and bound exhaustion):
\[
  \mathsf{Result}(A) \;::=\; \mathsf{Done}(A)
    \;\mid\; \mathsf{Missing}
    \;\mid\; \mathsf{Unsafe}
    \;\mid\; \mathsf{Invalid}
    \;\mid\; \mathsf{Exhausted}
\]
Upon convergence, it returns $\mathsf{Done}(u, o)$ with the sparse register update $u$ and outputs $o$. For design-level dynamic rejections matching Section~\ref{subsec:cyclith:rejection}, it returns $\mathsf{Missing}$ for combinational non-convergence or unbound signal reads and $\mathsf{Unsafe}$ for data-dependent runtime faults, together with $\mathsf{Invalid}$ when runtime inputs or states violate declared bit widths or array shapes. Finally, it returns $\mathsf{Exhausted}$ for evaluator bound exhaustion, an execution-parameter outcome indicating only that the configured finite bounds $(n, h)$ were insufficient to finish rather than a defect in the design. The declarative relation $\mathsf{Cycle}(i, s, u, o)$ denotes existentially bounded convergence, holding when $\mathsf{Eval}_{n,h}(i, s) = \mathsf{Done}(u, o)$ for some finite $(n, h)$.

For each admitted design $d \in \mathsf{AdmittedIR}$ (Section~\ref{subsec:cyclith:rejection}), \cyclith{} exposes the fail-closed evaluator $\mathsf{Eval}_{n,h}$ and packages it into an exported state-transition system $\mathcal{M}$ recording its non-clock data ports (\sref{cov:clk}), active clock-edge polarity (or clockless for combinational modules), and totalized sparse-update transition function $\delta_{\mathcal{M}} : \mathcal{I} \times \mathcal{R} \to \mathcal{U} \times \mathcal{O}$. When $\mathsf{Eval}_{n,h}(i, s) = \mathsf{Done}(u, o)$, $\delta_{\mathcal{M}}(i, s)$ returns $(u, o)$. Outside $\mathsf{Done}$, $\delta_{\mathcal{M}}$ returns $(\emptyset, \emptyset)$ solely as an uncertified default to totalize the function over raw hierarchical maps rather than as a valid stuttering transition. Well-typed port and register layouts are enforced separately by the hierarchical shape invariants $\mathsf{InputFit}(i)$, $\mathsf{StateFit}(s)$, $\mathsf{UpdateFit}(u)$, and $\mathsf{OutputFit}(o)$, ensuring that inputs $i$, register states $s$, sparse updates $u$, and outputs $o$ match the signal keys, bit widths, and array shapes declared in $d$. For each concrete design, the automated pipeline certifies via \texttt{rocq check} entry admission, single-clock validity, and port and state layout conformance. Combined with generic theorems mechanized once in Rocq, every exported system $\mathcal{M}$ satisfies~\eqref{eq:mtrs-of} for every converged execution under valid preserved-boundary submodules:
\begin{equation}\label{eq:mtrs-of}
\begin{aligned}
  & \forall i, s, u, o,\;
    \mathsf{InputFit}(i) \land \mathsf{StateFit}(s) \land \mathsf{Eval}_{n,h}(i, s) = \mathsf{Done}(u, o) \implies \\
  & \quad \delta_{\mathcal{M}}(i, s) = (u, o)
    \;\land\; \mathsf{Cycle}(i, s, u, o) \\
  & \quad \land\; \mathsf{OutputFit}(o)
    \;\land\; \mathsf{UpdateFit}(u)
    \;\land\; \mathsf{StateFit}(s \uplus u)
\end{aligned}
\end{equation}

This first-level certificate is discharged automatically for every admitted design and already supports deductive reasoning directly over $\mathsf{Eval}_{n,h}$ (or over $\delta_{\mathcal{M}}$ guarded by $\mathsf{Eval}_{n,h}(i, s) = \mathsf{Done}(u, o)$ in~\eqref{eq:mtrs-of}), preventing uncertified fallback values from being treated as valid transitions. For users who wish to eliminate the result guard during downstream deductive reasoning, \cyclith{} provides an additional second-level lifting theorem mechanized in Rocq. Given a user-supplied domain precondition $\mathsf{Pre}(i, s)$ (such as protocol or nonzero-divisor assumptions) and valid preserved-submodule contracts, once convergence $\forall i, s,\; \mathsf{InputFit}(i) \land \mathsf{StateFit}(s) \land \mathsf{Pre}(i, s) \implies \exists u, o,\; \mathsf{Eval}_{n,h}(i, s) = \mathsf{Done}(u, o)$ is proved, the theorem rules out all non-$\mathsf{Done}$ outcomes (both design rejections and $\mathsf{Exhausted}$), establishes that the $(\emptyset, \emptyset)$ default is unreachable on that domain, and certifies that $\delta_{\mathcal{M}}(i, s)$ directly yields valid, shape-preserving, and semantically faithful outputs and register updates across all admissible $(i, s)$ satisfying $\mathsf{Pre}(i, s)$.

\subsection{Selective Flattening}
\label{subsec:cyclith:sel-flatten}

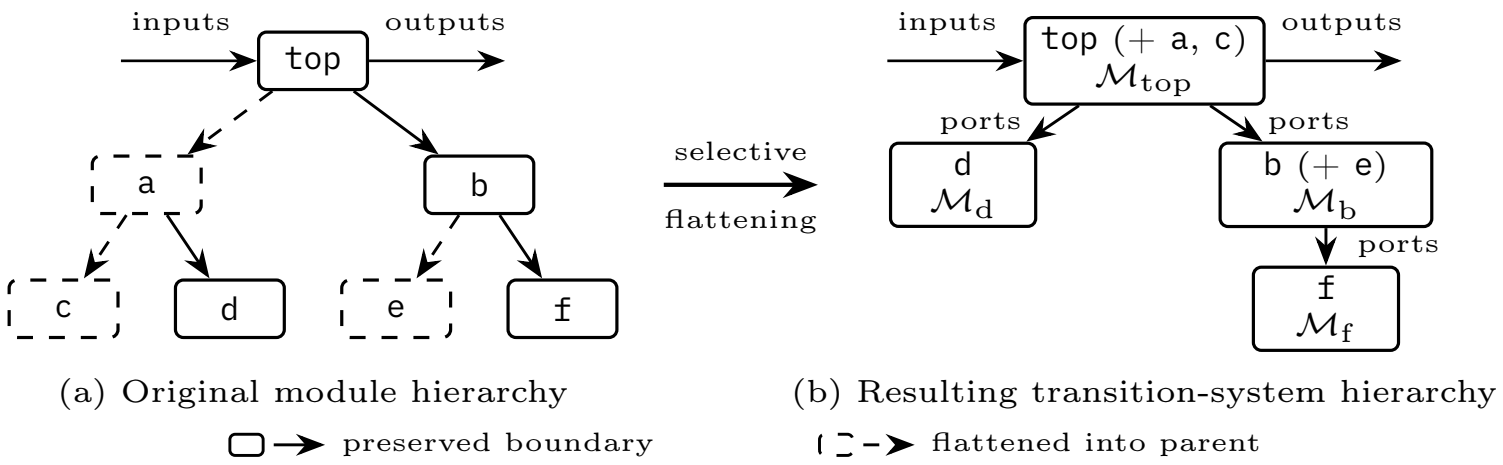
\begin{figure}[t]
\centering
\begin{tikzpicture}[
  font=\rmfamily\fontsize{6.0}{6.8}\selectfont,
  >=Stealth,
  tnode/.style={
    draw=black, line width=0.6pt, fill=white, rounded corners=1.5pt,
    align=center, minimum width=0.72cm, minimum height=0.38cm,
    inner xsep=2pt, inner ysep=1.5pt
  },
  fnode/.style={
    draw=black, line width=0.6pt, dashed, fill=white, rounded corners=1.5pt,
    align=center, minimum width=0.72cm, minimum height=0.38cm,
    inner xsep=2pt, inner ysep=1.5pt
  },
  rnode/.style={
    draw=black, line width=0.6pt, fill=white, rounded corners=1.5pt,
    align=center, minimum width=1.40cm, minimum height=0.48cm,
    inner xsep=3pt, inner ysep=1.5pt
  },
  edge/.style={->, line width=0.55pt, draw=black},
  fedge/.style={->, line width=0.55pt, dashed, draw=black},
  port/.style={->, line width=0.5pt, draw=black}
]

\node[tnode] (rL) at (2.00, 1.72) {\texttt{top}};
\draw[port] ([xshift=-0.90cm]rL.west) -- (rL.west)
  node[pos=0.44, above=1.5pt, font=\rmfamily\fontsize{5.5}{6.2}\selectfont] {inputs};
\draw[port] (rL.east) -- ([xshift=0.90cm]rL.east)
  node[pos=0.56, above=1.5pt, font=\rmfamily\fontsize{5.5}{6.2}\selectfont] {outputs};

\node[fnode] (aL) at (0.90, 0.90) {\texttt{a}};
\node[tnode] (bL) at (3.10, 0.90) {\texttt{b}};

\node[fnode] (cL) at (0.35, 0.08) {\texttt{c}};
\node[tnode] (dL) at (1.45, 0.08) {\texttt{d}};
\node[fnode] (eL) at (2.55, 0.08) {\texttt{e}};
\node[tnode] (fL) at (3.65, 0.08) {\texttt{f}};

\draw[fedge] (rL) -- (aL);
\draw[edge]  (rL) -- (bL);
\draw[fedge] (aL) -- (cL);
\draw[edge]  (aL) -- (dL);
\draw[fedge] (bL) -- (eL);
\draw[edge]  (bL) -- (fL);

\node[anchor=north, font=\rmfamily\fontsize{6.2}{7.2}\selectfont]
  at (2.00, -0.26) {(a) Original module hierarchy};

\draw[->, line width=0.8pt] (4.32, 0.90) -- (5.34, 0.90);
\node[anchor=south, font=\rmfamily\fontsize{5.5}{6.3}\selectfont]
  at (4.83, 0.95) {selective};
\node[anchor=north, font=\rmfamily\fontsize{5.5}{6.3}\selectfont]
  at (4.83, 0.85) {flattening};

\node[rnode] (rR) at (7.50, 1.72) {\texttt{top} (+ \texttt{a}, \texttt{c})\\$\mathcal{M}_{\mathrm{top}}$};
\draw[port] ([xshift=-0.90cm]rR.west) -- (rR.west)
  node[pos=0.44, above=1.5pt, font=\rmfamily\fontsize{5.5}{6.2}\selectfont] {inputs};
\draw[port] (rR.east) -- ([xshift=0.90cm]rR.east)
  node[pos=0.56, above=1.5pt, font=\rmfamily\fontsize{5.5}{6.2}\selectfont] {outputs};

\node[tnode, minimum width=0.96cm, minimum height=0.48cm] (dR) at (6.30, 0.90) {\texttt{d}\\$\mathcal{M}_{\mathrm{d}}$};
\node[rnode] (bR) at (8.70, 0.90) {\texttt{b} (+ \texttt{e})\\$\mathcal{M}_{\mathrm{b}}$};
\node[tnode, minimum width=0.96cm, minimum height=0.48cm] (fR) at (8.70, 0.08) {\texttt{f}\\$\mathcal{M}_{\mathrm{f}}$};

\draw[edge] (rR) -- (dR)
  node[midway, left=2.5pt, font=\rmfamily\fontsize{5.4}{6.2}\selectfont] {ports};
\draw[edge] (rR) -- (bR)
  node[midway, right=2.5pt, font=\rmfamily\fontsize{5.4}{6.2}\selectfont] {ports};
\draw[edge] (bR) -- (fR)
  node[midway, right=2.5pt, font=\rmfamily\fontsize{5.4}{6.2}\selectfont] {ports};

\node[anchor=north, font=\rmfamily\fontsize{6.2}{7.2}\selectfont]
  at (7.50, -0.26) {(b) Resulting transition-system hierarchy};

\draw[line width=0.55pt, draw=black, rounded corners=1pt]
  (1.45, -0.89) rectangle (1.67, -0.75);
\draw[edge] (1.74, -0.82) -- (2.08, -0.82);
\node[anchor=west, inner sep=1.5pt, font=\rmfamily\fontsize{5.5}{6.3}\selectfont]
  at (2.13, -0.82) {preserved boundary};

\draw[line width=0.55pt, dashed, draw=black, rounded corners=1pt]
  (5.35, -0.89) rectangle (5.57, -0.75);
\draw[fedge] (5.64, -0.82) -- (5.98, -0.82);
\node[anchor=west, inner sep=1.5pt, font=\rmfamily\fontsize{5.5}{6.3}\selectfont]
  at (6.03, -0.82) {flattened into parent};

\end{tikzpicture}
\caption{Selective per-node flattening converts an original module hierarchy
into a reduced transition-system hierarchy. 
}
\label{fig:tree-subst}
\end{figure}

Figure~\ref{fig:tree-subst} illustrates the selective flattening process on the module instantiation tree $T = (V, E, r)$ from Section~\ref{subsec:cyclith:typed-ir}.
For each non-root instance $w \in V \setminus \{r\}$, the user can independently choose either to flatten it into its parent module or to preserve its boundary. For external IP blocks or simulation stubs without a synthesizable RTL implementation, the boundary must be preserved.
Contracting all edges $(v, w) \in E$ pointing to flattened instances yields a reduced tree $T' = (V', E', r)$ (Figure~\ref{fig:tree-subst}(b)). Each node $v \in V'$ corresponds to a single-cycle transition system $\mathcal{M}_v = (\mathcal{I}_v, \mathcal{R}_v, \mathcal{O}_v, \delta_v)$ over raw hierarchical state-map carriers $\mathcal{I}_v$, $\mathcal{R}_v$, $\mathcal{U}_v$, and $\mathcal{O}_v$ (whose shape-valid subsets are carved out by the fit invariants of Section~\ref{subsec:cyclith:cert}), with sparse-update transition function $\delta_v : \mathcal{I}_v \times \mathcal{R}_v \to \mathcal{U}_v \times \mathcal{O}_v$ inducing next-state transition $T_v(i, s) = (s \uplus u, o)$ for $(u, o) = \delta_v(i, s)$ (Section~\ref{subsec:bg:sv-as-trans}). This system merges $v$ with all descendants flattened into $v$, evaluates their combinational logic jointly, and keeps an opaque independent subtree storing $s_w \in \mathcal{R}_w$ for each preserved edge $(v, w) \in E'$.
Each preserved-boundary submodule $w$ can be bound either to a transition system independently translated by \cyclith{} or to a specification written manually in the proof assistant.
During combinational settling, the parent interacts with $w$ through an atomic port interface: once all non-clock inputs $i_w \in \mathcal{I}_w$ are resolved, the parent atomically invokes $(u_w, o_w) = \delta_w(i_w, s_w)$, writes the outputs $o_w$ back to parent wires, and commits the sparse update $u_w$ via $\uplus$ at the clock edge.
We denote the resulting top-level transition system for the reduced tree $T'$ by $\mathcal{M}_{T'} = (\mathcal{I}_r, \mathcal{R}_{T'}, \mathcal{O}_r, \delta_{T'})$.

This atomic port interface imposes four structural admissibility requirements for every preserved edge $(v, w) \in E'$.
First, because $\delta_w$ requires all non-clock inputs $i_w$ to settle before producing $o_w$, conservatively treating every output of each preserved submodule as dependent on all of its non-clock inputs must yield an acyclic dependency graph across preserved interfaces. Any submodule participating in a single-module or cross-module interface cycle, including Moore-style paths where a registered output feeds back into preserved inputs, must therefore be flattened into its parent so that combinational settling resolves the path jointly. Second, the parent must resolve every non-clock input port in $\mathcal{I}_w$, including any port that is unused inside $w$.
Third, parent \texttt{always\_ff} blocks must not drive blocking writes combinationally into $w$'s input ports, excluding Active-region write-read races with sequential logic inside $w$ or an external IP block.
Fourth, each preserved submodule must match the parent's single-clock active-edge polarity, and any purely combinational submodule carrying an unused one-bit clock pin declares that pin explicitly so it is excluded consistently from $\mathcal{I}_w$. Submodules that receive the top-level clock through multiple distinct input ports are flattened rather than preserved as single-clock interfaces.

Let $\mathcal{M}_{\mathrm{flat}} = (\mathcal{I}_r, \mathcal{R}_{\mathrm{flat}}, \mathcal{O}_r, \delta_{\mathrm{flat}})$ denote the fully flattened reference system obtained by flattening every $w \in V \setminus \{r\}$ into $r$. When every instance in $T$ has an RTL implementation, any reduced tree $T'$ partitions the same set of underlying registers declared in $V$. Consequently, there exists a canonical state bijection $\phi_{T'} : \mathcal{R}_{T'} \xrightarrow{\sim} \mathcal{R}_{\mathrm{flat}}$ mapping each hierarchical state of $\mathcal{M}_{T'}$ to the corresponding flattened state.
We mechanize in Rocq a compositional boundary-substitution theorem for single-level replacement under three explicit hypotheses: certified submodule boundary contracts, hierarchical state isomorphism $\phi_{T'}$, and a causal-settlement premise requiring that the preserved-boundary system settles its combinational phase with valid submodule updates and agrees with the flattened combinational settlement at every preserved boundary. Whenever $\mathcal{M}_{\mathrm{flat}}$ converges under these hypotheses, single-level substitution produces the same top-level outputs as the fully flattened circuit and preserves state isomorphism $\phi_{T'}$ after committing updates via $\uplus$.
By induction over any finite input sequence whose inputs and intermediate states satisfy these domain and boundary-settlement obligations at every step, this single-cycle correspondence lifts to multi-cycle trace equivalence. Together with single-cycle determinism (Section~\ref{subsec:cyclith:sem}) and transitivity through $\mathcal{M}_{\mathrm{flat}}$, valid cut choices compose bottom-up across multi-level hierarchies. Specifically, for any well-typed $(i, s)$ satisfying $\mathsf{InputFit}(i)$, $\mathsf{StateFit}(s)$, and these boundary-substitution hypotheses for two reduced trees $T'_1$ and $T'_2$ on which $\mathcal{M}_{\mathrm{flat}}$ converges, define $s_k = \phi_{T'_k}^{-1}(s)$ and $(u_k, o_k) = \delta_{T'_k}(i, s_k)$ for $k \in \{1, 2\}$. Then $T'_1$ and $T'_2$ yield identical top-level outputs $o_1 = o_2$ and isomorphic next states $\phi_{T'_1}(s_1 \uplus u_1) = \phi_{T'_2}(s_2 \uplus u_2)$. External IP blocks and handwritten specifications have no flattened RTL counterpart and are instead composed against their certified boundary contracts.

\subsection{TCB Discussion}
\label{sec:tcb-discuss}

Following L{\"o}{\"o}w's separation of static elaboration and runtime event-driven simulation semantics~\cite{loow2025simulation}, \cyclith divides the translation from SystemVerilog RTL to a cycle-level verification model into two stages decoupled by Typed IR. The frontend performs static elaboration and preserves procedural and concurrent constructs in Typed IR. The backend formalizes the dynamic concurrent semantics in Gallina and certifies each imported design with kernel-checked proofs.
Frontend static elaboration is a necessary step when handling complex modern SystemVerilog designs. To the best of our knowledge, no formally verified frontend currently supports full SystemVerilog static elaboration directly within a proof assistant. Verification frameworks must therefore choose between building a custom frontend inside the proof assistant and reusing an external compiler frontend.
Implementing parsing and elaboration inside a proof assistant often restricts the supported language subset due to the complexity of SystemVerilog's static rules. For example, the formalization of Choi et~al.~\cite{choi2025revamping} covers a restricted subset of Verilog that omits common SystemVerilog constructs such as \texttt{for}-generate, \texttt{package}, \texttt{typedef}, and \texttt{enum}, and it still requires external preprocessing before verifying designs. Moreover, semantic discrepancies can still arise between handwritten rules and the standard. Consequently, avoiding an external compiler frontend does not eliminate the frontend TCB. Instead, the TCB shifts to external preprocessing scripts, manual RTL rewriting, or trust assumptions about the correctness of handwritten rules.

Layered separation of an unverified frontend from a kernel-checked backend is also common practice in formal verification. These designs delegate parsing and type resolution to an unverified frontend, and they keep dynamic semantics and verification proofs mechanized inside the proof assistant. For software, CompCert~\cite{leroy2009compcert} uses an unverified frontend for C preprocessing and elaboration, and the Verified Software Toolchain (VST)~\cite{appel2011vst} reuses CompCert's unverified \texttt{clightgen} tool to generate Clight representations~\cite{blazy2009clight}. For hardware, the equivalence checking framework Vera~\cite{pardalos2025vera} similarly adopts slang as its SystemVerilog frontend. Adopting slang enables \cyclith to cover a broader subset of SystemVerilog syntax, and dynamic concurrent semantics remain mechanized in Rocq with kernel-checked proofs.

Some existing toolchains couple frontend processing and backend lowering within a single unverified pipeline, as reviewed in Section~\ref{subsec:eval:baselines}. Such designs lower behavioral RTL into low-level netlists or graph representations in an unverified stage. They therefore place the translation of concurrent behavioral semantics into the TCB and make it difficult to decompose and audit the frontend TCB afterward. By contrast, because Typed IR separates frontend static elaboration from backend dynamic semantics, the frontend TCB can be decomposed and reduced incrementally. Recent work has begun formalizing individual static frontend rules of SystemVerilog in proof assistants. For instance, Desfrene et~al.~\cite{desfrene2026bitwidth} formalize and verify a bidirectional type system for IEEE~1800-2023~\cite{ieee1800-2023} bit-width determination in Rocq~\cite{rocq}. Building on this separation, our future work aims to gradually replace or validate individual frontend steps above Typed IR using formally verified components for bit width, signedness, and elaboration.

\section{Related Work \& Evaluation}\label{sec:eval}

\subsection{Baselines and Related Work}\label{subsec:eval:baselines}

\begin{table}[t]
\centering
\caption{Paradigm-neutral comparison of Rocq and Lean~4 hardware verification frameworks (\texttt{S}/\texttt{Y} = \texttt{pyslang}/Yosys). \emph{Beyond Kernel} \tcbtag{} lists what is trusted outside the proof kernel. \emph{Semantic Soundness} \certtag{} gives the guarantee linking the target model to RTL scheduling semantics: \textcolor{passfg}{\textbf{Proved, fail-closed}} = kernel-checked equivalence with preconditions automatically discharged/guarded; \emph{hyp.} = unchecked well-formedness hypotheses ($^\ddagger$no mixed \texttt{=}/\texttt{<=}); \emph{Direct} = event-driven semantics without cycle abstraction; \emph{External} = unverified check outside the kernel (roundtrip or translation validation, TV). \textcolor{passfg}{\textbf{Selective}} = kernel-checked selective flattening.}
\label{tab:tcb-comparison}
\scriptsize
\setlength{\tabcolsep}{2.4pt}
\setlength{\aboverulesep}{0pt}
\setlength{\belowrulesep}{0pt}
\renewcommand{\arraystretch}{1.20}
\begin{tabular}{@{}l l l l l@{}}
\toprule
\addlinespace[2pt]
\textbf{Framework} (ITP) & \shortstack[l]{\textbf{Beyond}\\\textbf{Kernel} \tcbtag} & \textbf{Target Model} & \shortstack[l]{\textbf{Semantic}\\\textbf{Soundness} \certtag} & \textbf{Hierarchy} \\
\addlinespace[1.5pt]
\midrule
\textbf{\cyclith} (Rocq) & slang + IR lowering & Cycle TS (\texttt{2-st}) & \cpass{Proved, fail-closed} & \cpass{Selective} \\
\begin{tabular}[c]{@{}l@{}}\textbf{VerilRocq/VerilLean}\\\cite{choi2025revamping} (Rocq / Lean~4)\end{tabular} & Manual AST & Cycle TS (\texttt{2-st}) & \cwarn{Proved (hyp.$^\ddagger$)} & Module \\
\textbf{proglib}~\cite{proglib} (Lean~4) & \texttt{pyslang} + JSON IR & Event (\texttt{4-st}) & Direct (event-driven) & Scalar \\
\textbf{v2lean (S)}~\cite{fang2026leanhardware} (Lean~4) & \texttt{pyslang} + reflection & Clocked (\texttt{4-st}) & Stmt-lowering only & Inlined \\
\textbf{v2lean (Y)}~\cite{fang2026leanhardware} (Lean~4) & Synthesis (Yosys) & Netlist (\texttt{2-st}) & External (roundtrip) & Flattened \\
\textbf{Sparkle}~\cite{sparkle} (Lean~4) & Parser + emitter & BitVec (\texttt{2-st}) & \cfail{None (\texttt{sorry})} & Dropped \\
\textbf{LiveHD} $\to$ \textbf{Lean~4}~\cite{livehd-lean} & Synthesis (LiveHD) & \texttt{LGraph} (\texttt{2-st}) & External (TV) & Flattened \\
\bottomrule
\end{tabular}
\end{table}

\textbf{VerilRocq} (the Rocq semantics of Choi et~al.~\cite{choi2025revamping,verilrocq}) and \textbf{VerilLean}~\cite{verillean} (Lean~4) share the same least-fixpoint cycle-level semantic foundation as \cyclith{} and prove equivalence to scheduling semantics inside the proof assistant. However, neither provides a SystemVerilog frontend. Their analysis passes extract only port identifiers and lack verified static admission checks.
\textbf{Sparkle}~\cite{sparkle} (Lean~4) is primarily a signal-level HDL and C++ JIT simulator embedded in Lean~4. It also includes a handwritten parser (\texttt{SVParser}) and a Lean emitter (\texttt{Verify.}\allowbreak\texttt{moduleToLean}).
\textbf{proglib}~\cite{proglib} (Lean~4) uses slang via \texttt{pyslang}~\cite{slang} for frontend elaboration and exports a symbol-level JSON IR. However, it models four-state event-driven semantics in Lean~4 with an external scheduling oracle. It does not automatically certify deterministic cycle-level transition systems.
\textbf{LeanHardware}~\cite{fang2026leanhardware,leanhardware-repo} (Lean~4) provides the open-source \texttt{v2lean}/\allowbreak\texttt{LeanRTL} translation framework with two import paths. The \texttt{symbolic} path applies Yosys~\cite{wolf2013yosys} synthesis and flattening (\texttt{proc}; \texttt{flatten}; \texttt{memory\_map}) to lower RTL into a flat RTL Intermediate Language (RTLIL) netlist for Lean~4. The direct path (\texttt{fourstate}, \texttt{clocked}, and \texttt{system}) translates the \texttt{pyslang} AST directly into four-state Lean~4 models with statement-lowering proofs. Elaboration and frontend reflection remain in the unverified boundary.
More recently, \textbf{Rtl2lean}~\cite{lyu2026rtl2lean} and \textbf{QiMeng-TheoremV}~\cite{cao2026theoremv} explore LLM-assisted theorem-proving workflows for Lean~4 using \texttt{pyslang} and Yosys-to-Lean compilation, respectively. Neither project has open-sourced its translator implementation.
Finally, Yosys~\cite{wolf2013yosys} and LiveHD~\cite{wang2020livehd} provide the unverified lowering stage for Lean~4 workflows, such as LeanHardware~\cite{fang2026leanhardware}, QiMeng-TheoremV~\cite{cao2026theoremv}, or LiveHD's translation-validation pass~\cite{livehd-lean}. These pipelines couple frontend processing with behavioral lowering to bit-level netlists or \texttt{LGraph} inside the unverified stage.
Table~\ref{tab:tcb-comparison} summarizes the main architectural and trust-boundary differences among these frameworks.

\subsection{Coverage Comparison}\label{subsec:eval:coverage}

\begin{table}[p]
\centering
\caption{Import coverage across 5 complete open-source repositories. \textbf{Time} and \textbf{RSS} give \cyclith{} end-to-end certification wall time and peak memory. 
\checkmark/$\cdot$ = pass/fail, \textcolor{warnfg}{\textbf{\checkmark}$^\dagger$} = pass on an IEEE-1800-fixed or scope-adapted file (including Sparkle on \texttt{dcr}), \textcolor{warnfg}{\checkmark$^*$} = preprocessed Lean~4 typecheck omitting outputs, memories, and instances. 
Shaded \textcolor{passfg}{\textbf{green}} = direct behavioral pass, light \textcolor{warnfg}{amber} = conditional or partial pass, \textcolor{failfg}{gray} = fail.}
\label{tab:coverage-full}
\begingroup
\newcommand{\tunit}{6.5pt}
\newcommand{\tsp}{\hspace*{\tunit}}
\newcommand{\tbar}{\makebox[\tunit][l]{\color{black!45}\hspace{1.8pt}\smash{\raisebox{-0.55ex}{\rule{0.4pt}{2.4ex}}}}}
\newcommand{\tbr}{\makebox[\tunit][l]{\color{black!45}\hspace{1.8pt}\smash{\rlap{\raisebox{-0.55ex}{\rule{0.4pt}{2.4ex}}}\raisebox{0.5ex}{\rule{3.5pt}{0.4pt}}}}}
\newcommand{\tlst}{\makebox[\tunit][l]{\color{black!45}\hspace{1.8pt}\smash{\rlap{\raisebox{0.5ex}{\rule{0.4pt}{1.35ex}}}\raisebox{0.5ex}{\rule{3.5pt}{0.4pt}}}}}
\fontsize{6.5pt}{7.1pt}\selectfont
\setlength{\tabcolsep}{3.3pt}
\setlength{\aboverulesep}{0pt}
\setlength{\belowrulesep}{0pt}
\renewcommand{\arraystretch}{0.95}
\begin{tabularx}{\textwidth}{@{}l c r r X @{\hspace{6pt}} c c c@{}}
\toprule
\addlinespace[1.5pt]
 & \multicolumn{4}{c}{\textbf{\cyclith}} & & & \\
\cmidrule(lr){2-5}
\textbf{Module (Hierarchy)} & \textbf{Pass} & \shortstack[r]{\textbf{Time}\\\textbf{(s)}} & \shortstack[r]{\textbf{RSS}\\\textbf{(GB)}} & \textbf{Note / Reason} & \textbf{Sparkle} & \textbf{proglib} & \shortstack{\textbf{v2lean}\\{\tiny S/Y}} \\
\addlinespace[1.5pt]

\midrule
\rowcolor{black!6}\multicolumn{8}{@{}l@{}}{\textbf{adam-maj/tiny-gpu} (12 modules)} \\
\texttt{gpu} & \cfail{$\cdot$} & -- & -- & Comma; \texttt{break} & \cfail{$\cdot$} & \cfail{$\cdot$} & \cfail{$\cdot$/$\cdot$} \\
\tbr \texttt{dcr} & \cwarn{\textbf{\checkmark}$^{\smash{\dagger}}$} & 16.9 & 0.42 & IEEE-1800 comma & \cwarn{\checkmark$^{\smash{*\dagger}}$} & \cfail{$\cdot$} & \cpass{\checkmark/\checkmark} \\
\tbr \texttt{dispatch} & \cpass{\checkmark} & 17.1 & 0.45 &  & \cfail{$\cdot$} & \cfail{$\cdot$} & \cfail{$\cdot$/$\cdot$} \\
\tbr \texttt{controller} & \cfail{$\cdot$} & -- & -- & Arr.\ init; \texttt{break} & \cfail{$\cdot$} & \cfail{$\cdot$} & \cfail{$\cdot$/$\cdot$} \\
\tlst \texttt{core} & \cfail{$\cdot$} & -- & -- & Comma; \texttt{break} & \cfail{$\cdot$} & \cfail{$\cdot$} & \cfail{$\cdot$/$\cdot$} \\
\tsp\tbr \texttt{alu} & \cpass{\checkmark} & 16.9 & 0.43 &  & \cfail{$\cdot$} & \cfail{$\cdot$} & \cpass{\checkmark/\checkmark} \\
\tsp\tbr \texttt{decoder} & \cpass{\checkmark} & 17.3 & 0.46 &  & \cfail{$\cdot$} & \cfail{$\cdot$} & \cpass{\checkmark/\checkmark} \\
\tsp\tbr \texttt{fetcher} & \cwarn{\textbf{\checkmark}$^{\smash{\dagger}}$} & 16.9 & 0.43 & IEEE-1800 comma & \cfail{$\cdot$} & \cfail{$\cdot$} & \cpass{\checkmark/\checkmark} \\
\tsp\tbr \texttt{lsu} & \cpass{\checkmark} & 17.1 & 0.45 &  & \cfail{$\cdot$} & \cfail{$\cdot$} & \cpass{\checkmark/\checkmark} \\
\tsp\tbr \texttt{pc} & \cpass{\checkmark} & 16.9 & 0.43 &  & \cfail{$\cdot$} & \cfail{$\cdot$} & \cpass{\checkmark/\checkmark} \\
\tsp\tbr \texttt{registers} & \cpass{\checkmark} & 17.1 & 0.45 &  & \cfail{$\cdot$} & \cfail{$\cdot$} & \cfail{$\cdot$/$\cdot$} \\
\tsp\tlst \texttt{scheduler} & \cfail{$\cdot$} & -- & -- & Comma; \texttt{break} & \cfail{$\cdot$} & \cfail{$\cdot$} & \cfail{$\cdot$/$\cdot$} \\
\midrule
\rowcolor{black!6}\multicolumn{8}{@{}l@{}}{\textbf{olofk/serv} (18 modules)} \\
\texttt{serv\_rf\_top} & \cpass{\checkmark} & 32.7 & 0.77 &  & \cfail{$\cdot$} & \cfail{$\cdot$} & \cfail{$\cdot$/$\cdot$} \\
\tbr \texttt{serv\_rf\_ram} & \cpass{\checkmark} & 17.0 & 0.44 &  & \cfail{$\cdot$} & \cfail{$\cdot$} & \cfail{$\cdot$/$\cdot$} \\
\tbr \texttt{serv\_rf\_ram\_if} & \cpass{\checkmark} & 17.2 & 0.45 &  & \cfail{$\cdot$} & \cfail{$\cdot$} & \cwarn{$\cdot$/\checkmark} \\
\tlst \texttt{serv\_top} & \cpass{\checkmark} & 27.5 & 0.70 &  & \cfail{$\cdot$} & \cfail{$\cdot$} & \cwarn{$\cdot$/\checkmark} \\
\tsp\tbr \texttt{serv\_aligner} & \cpass{\checkmark} & 16.9 & 0.44 &  & \cwarn{\checkmark$^{\smash{*}}$} & \cfail{$\cdot$} & \cpass{\checkmark/\checkmark} \\
\tsp\tbr \texttt{serv\_alu} & \cpass{\checkmark} & 17.1 & 0.43 &  & \cfail{$\cdot$} & \cfail{$\cdot$} & \cwarn{$\cdot$/\checkmark} \\
\tsp\tbr \texttt{serv\_bufreg} & \cpass{\checkmark} & 17.1 & 0.44 &  & \cfail{$\cdot$} & \cfail{$\cdot$} & \cwarn{$\cdot$/\checkmark} \\
\tsp\tbr \texttt{serv\_bufreg2} & \cpass{\checkmark} & 17.1 & 0.45 &  & \cfail{$\cdot$} & \cfail{$\cdot$} & \cwarn{$\cdot$/\checkmark} \\
\tsp\tbr \texttt{serv\_compdec} & \cpass{\checkmark} & 17.4 & 0.47 &  & \cwarn{\checkmark$^{\smash{*}}$} & \cfail{$\cdot$} & \cpass{\checkmark/\checkmark} \\
\tsp\tbr \texttt{serv\_csr} & \cpass{\checkmark} & 17.3 & 0.46 &  & \cfail{$\cdot$} & \cfail{$\cdot$} & \cwarn{$\cdot$/\checkmark} \\
\tsp\tbr \texttt{serv\_ctrl} & \cpass{\checkmark} & 17.2 & 0.45 &  & \cfail{$\cdot$} & \cfail{$\cdot$} & \cwarn{$\cdot$/\checkmark} \\
\tsp\tbr \texttt{serv\_decode} & \cpass{\checkmark} & 18.1 & 0.49 &  & \cwarn{\checkmark$^{\smash{*}}$} & \cfail{$\cdot$} & \cwarn{$\cdot$/\checkmark} \\
\tsp\tbr \texttt{serv\_immdec} & \cpass{\checkmark} & 17.1 & 0.45 &  & \cfail{$\cdot$} & \cfail{$\cdot$} & \cwarn{$\cdot$/\checkmark} \\
\tsp\tbr \texttt{serv\_mem\_if} & \cpass{\checkmark} & 17.1 & 0.43 &  & \cfail{$\cdot$} & \cfail{$\cdot$} & \cwarn{$\cdot$/\checkmark} \\
\tsp\tbr \texttt{serv\_rf\_if} & \cpass{\checkmark} & 17.1 & 0.45 &  & \cfail{$\cdot$} & \cfail{$\cdot$} & \cwarn{$\cdot$/\checkmark} \\
\tsp\tbr \texttt{serv\_state} & \cpass{\checkmark} & 17.4 & 0.47 &  & \cfail{$\cdot$} & \cfail{$\cdot$} & \cwarn{$\cdot$/\checkmark} \\
\tsp\tlst \texttt{serv\_debug} & \cfail{$\cdot$} & -- & -- & Decl.\ init.\ (\texttt{DEBUG=1}) & \cwarn{\checkmark$^{\smash{*}}$} & \cfail{$\cdot$} & \cfail{$\cdot$/$\cdot$} \\
\texttt{serv\_synth\_wrapper} & \cpass{\checkmark} & 31.2 & 0.76 & Wraps \texttt{top}, \texttt{rf\_ram\_if} & \cfail{$\cdot$} & \cfail{$\cdot$} & \cwarn{$\cdot$/\checkmark} \\
\midrule
\rowcolor{black!6}\multicolumn{8}{@{}l@{}}{\textbf{liangkangnan/tinyriscv} (12 modules)} \\
\texttt{tinyriscv} & \cpass{\checkmark} & 45.3 & 0.95 &  & \cfail{$\cdot$} & \cfail{$\cdot$} & \cfail{$\cdot$/$\cdot$} \\
\tbr \texttt{pc\_reg} & \cpass{\checkmark} & 16.9 & 0.42 &  & \cfail{$\cdot$} & \cfail{$\cdot$} & \cpass{\checkmark/\checkmark} \\
\tbr \texttt{if\_id} & \cpass{\checkmark} & 17.1 & 0.45 &  & \cfail{$\cdot$} & \cfail{$\cdot$} & \cpass{\checkmark/\checkmark} \\
\tbr \texttt{id} & \cpass{\checkmark} & 17.7 & 0.48 &  & \cwarn{\checkmark$^{\smash{*}}$} & \cfail{$\cdot$} & \cfail{$\cdot$/$\cdot$} \\
\tbr \texttt{id\_ex} & \cpass{\checkmark} & 18.4 & 0.49 &  & \cfail{$\cdot$} & \cfail{$\cdot$} & \cpass{\checkmark/\checkmark} \\
\tbr \texttt{ex} & \cpass{\checkmark} & 20.3 & 0.60 &  & \cwarn{\checkmark$^{\smash{*}}$} & \cfail{$\cdot$} & \cfail{$\cdot$/$\cdot$} \\
\tbr \texttt{regs} & \cpass{\checkmark} & 17.0 & 0.43 &  & \cwarn{\checkmark$^{\smash{*}}$} & \cfail{$\cdot$} & \cfail{$\cdot$/$\cdot$} \\
\tbr \texttt{ctrl} & \cpass{\checkmark} & 16.9 & 0.44 &  & \cwarn{\checkmark$^{\smash{*}}$} & \cfail{$\cdot$} & \cpass{\checkmark/\checkmark} \\
\tbr \texttt{csr\_reg} & \cpass{\checkmark} & 17.3 & 0.46 &  & \cfail{$\cdot$} & \cfail{$\cdot$} & \cpass{\checkmark/\checkmark} \\
\tbr \texttt{div} & \cpass{\checkmark} & 17.4 & 0.46 &  & \cfail{$\cdot$} & \cfail{$\cdot$} & \cpass{\checkmark/\checkmark} \\
\tlst \texttt{clint} & \cpass{\checkmark} & 17.3 & 0.46 &  & \cfail{$\cdot$} & \cfail{$\cdot$} & \cfail{$\cdot$/$\cdot$} \\
\texttt{rib} & \cpass{\checkmark} & 17.7 & 0.48 & Standalone bus & \cwarn{\checkmark$^{\smash{*}}$} & \cfail{$\cdot$} & \cwarn{$\cdot$/\checkmark} \\
\midrule
\rowcolor{black!6}\multicolumn{8}{@{}l@{}}{\textbf{YosysHQ/picorv32} (8 modules)} \\
\texttt{picorv32\_axi} & \cfail{$\cdot$} & -- & -- & Wraps \texttt{picorv32} (\texttt{task}) & \cfail{$\cdot$} & \cfail{$\cdot$} & \cfail{$\cdot$/$\cdot$} \\
\tbr \texttt{picorv32\_axi\_adapter} & \cpass{\checkmark} & 17.1 & 0.45 &  & \cfail{$\cdot$} & \cfail{$\cdot$} & \cpass{\checkmark/\checkmark} \\
\tlst \texttt{picorv32} & \cwarn{\textbf{\checkmark}$^{\smash{\dagger}}$} & 29.0 & 0.92 & \texttt{task}/\texttt{\textquotesingle{}bx}/rst adapt. & \cfail{$\cdot$} & \cfail{$\cdot$} & \cfail{$\cdot$/$\cdot$} \\
\tsp\tbr \texttt{picorv32\_pcpi\_mul} & \cpass{\checkmark} & 17.5 & 0.46 &  & \cfail{$\cdot$} & \cfail{$\cdot$} & \cwarn{$\cdot$/\checkmark} \\
\tsp\tbr \texttt{picorv32\_pcpi\_fast\_mul} & \cpass{\checkmark} & 17.3 & 0.46 &  & \cfail{$\cdot$} & \cfail{$\cdot$} & \cpass{\checkmark/\checkmark} \\
\tsp\tbr \texttt{picorv32\_pcpi\_div} & \cpass{\checkmark} & 17.2 & 0.45 &  & \cfail{$\cdot$} & \cfail{$\cdot$} & \cpass{\checkmark/\checkmark} \\
\tsp\tlst \texttt{picorv32\_regs} & \cpass{\checkmark} & 16.9 & 0.42 &  & \cfail{$\cdot$} & \cfail{$\cdot$} & \cfail{$\cdot$/$\cdot$} \\
\texttt{picorv32\_wb} & \cfail{$\cdot$} & -- & -- & Wraps \texttt{picorv32} (\texttt{task}) & \cfail{$\cdot$} & \cfail{$\cdot$} & \cfail{$\cdot$/$\cdot$} \\
\midrule
\rowcolor{black!6}\multicolumn{8}{@{}l@{}}{\textbf{ultraembedded/core\_ddr3\_controller} (9 modules)} \\
\texttt{ddr3\_axi} & \cwarn{\textbf{\checkmark}$^{\smash{\dagger}}$} & 29.2 & 0.73 & IEEE-1800 fwd.\ decl. & \cwarn{\checkmark$^{\smash{*}}$} & \cfail{$\cdot$} & \cfail{$\cdot$/$\cdot$} \\
\tbr \texttt{ddr3\_axi\_pmem} & \cwarn{\textbf{\checkmark}$^{\smash{\dagger}}$} & 18.8 & 0.50 & IEEE-1800 fwd.\ decl. & \cfail{$\cdot$} & \cfail{$\cdot$} & \cfail{$\cdot$/$\cdot$} \\
\tbar\tlst \texttt{ddr3\_axi\_pmem\_fifo} & \cpass{\checkmark} & 17.0 & 0.43 &  & \cfail{$\cdot$} & \cfail{$\cdot$} & \cfail{$\cdot$/$\cdot$} \\
\tbr \texttt{ddr3\_axi\_retime} & \cpass{\checkmark} & 18.5 & 0.50 &  & \cwarn{\checkmark$^{\smash{*}}$} & \cfail{$\cdot$} & \cfail{$\cdot$/$\cdot$} \\
\tbar\tlst \texttt{ddr3\_axi\_retime\_fifo} & \cpass{\checkmark} & 17.0 & 0.43 &  & \cfail{$\cdot$} & \cfail{$\cdot$} & \cwarn{$\cdot$/\checkmark} \\
\tlst \texttt{ddr3\_core} & \cpass{\checkmark} & 20.2 & 0.53 &  & \cfail{$\cdot$} & \cfail{$\cdot$} & \cfail{$\cdot$/$\cdot$} \\
\tsp\tbr \texttt{ddr3\_fifo} & \cpass{\checkmark} & 17.0 & 0.43 &  & \cfail{$\cdot$} & \cfail{$\cdot$} & \cwarn{$\cdot$/\checkmark} \\
\tsp\tlst \texttt{ddr3\_dfi\_seq} & \cpass{\checkmark} & 17.9 & 0.49 &  & \cfail{$\cdot$} & \cfail{$\cdot$} & \cfail{$\cdot$/$\cdot$} \\
\tsp\tsp\tlst \texttt{ddr3\_dfi\_fifo} & \cpass{\checkmark} & 16.9 & 0.43 &  & \cfail{$\cdot$} & \cfail{$\cdot$} & \cfail{$\cdot$/$\cdot$} \\
\midrule
\textbf{Total} & \textbf{47+5} & & &  & 11 & 0 & 17/34 \\
\bottomrule
\end{tabularx}
\endgroup
\end{table}

To avoid cherry-picking, we evaluate \cyclith{} exhaustively on all 59 modules from 5 complete open-source GitHub hardware repositories: \texttt{tiny-gpu} (12 modules), \texttt{serv} (18), \texttt{tinyriscv} (12), \texttt{picorv32} (8), and \texttt{core\_ddr3\_controller} (9 portable RTL modules, excluding FPGA-vendor PHY primitive wrappers).
We strip only non-functional boilerplate (\texttt{\textasciigrave{}timescale}, assertions, simulation checks, and vendor lint directives), and run all automated baselines on the same staged files (with exact file lists, include paths, macros, and parameter overrides; Sparkle additionally runs \mbox{\texttt{iverilog -E}}).
Because VerilRocq and VerilLean lack a SystemVerilog parser, automated import does not apply to them.
Table~\ref{tab:coverage-full} reports per-module coverage, instantiation dependencies, failure causes, and \cyclith{} certification cost.

Two sets of minimal edits are tracked separately as \textcolor{warnfg}{\textbf{\checkmark}$^\dagger$}.
First, we apply minor IEEE-1800 conformance fixes to two upstream repositories.
In \texttt{tiny-gpu}, six modules contain trailing commas in port/parameter lists (\texttt{dcr}, \texttt{fetcher}, \texttt{scheduler}, \texttt{core}, and \texttt{gpu}) or scalar-to-unpacked-array resets (\texttt{controller}); repairing only those violations unblocks \texttt{dcr} and \texttt{fetcher} (and Sparkle on \texttt{dcr}), leaving \texttt{break} as the single remaining gap on the other four modules.
In \texttt{core\_ddr3\_controller}, \texttt{ddr3\_axi\_pmem.v} uses \texttt{awvalid\_w} before its declaration; adding a one-line forward declaration unblocks \texttt{ddr3\_axi\_pmem} and \texttt{ddr3\_axi} so all 9/9 modules certify (top-level \texttt{ddr3\_axi} in 29.2\,s / 0.73\,GB).
Second, for \texttt{picorv32}, the unedited monolithic \texttt{picorv32.v} certifies 5/8 modules directly; only \texttt{picorv32} (and its wrappers \texttt{picorv32\_axi} and \texttt{picorv32\_wb}) fail due to an empty simulation \texttt{task}.
Scoping \texttt{picorv32} to our two-state synchronous profile (removing that \texttt{task}, replacing \texttt{\textquotesingle{}bx} with \texttt{\textquotesingle{}b0}, and moving register-file initialization to synchronous reset) certifies the full CPU core in 29.0\,s.
On \texttt{serv}, \cyclith{} certifies 17/18 modules directly; only \texttt{serv\_debug} (guarded by \texttt{DEBUG=1}) fails due to declaration-site register initializers.
On \texttt{tinyriscv}, \cyclith{} certifies all 12/12 modules directly, including the top-level CPU (\texttt{tinyriscv}, 45.3\,s / 0.95\,GB).

Overall, \cyclith{} certifies \textbf{47/59} unmodified modules and \textbf{52/59} with the documented fixes/adaptations, outperforming every automated baseline in both modes and across all five repositories.
End-to-end certification runs in a median of 17.2\,s and 0.45\,GB peak RSS (max 45.3\,s and 0.95\,GB on \texttt{tinyriscv}).
By contrast, \texttt{proglib} passes 0/59 (4 elaboration errors, 24 unsupported AST nodes, 6 Lean load failures, and 25 semantic \texttt{hasUnsupported} rejections).
\texttt{v2lean} (\texttt{S}) passes 17/59, failing on 38 unsupported constructs (e.g., unpacked arrays and non-integral values), 1 \texttt{GenerateBlock} error, and 3 Lean~4 timeouts ($>$120\,s).
\texttt{v2lean} (\texttt{Y}) passes 34/59 by delegating behavioral lowering to Yosys, with remaining failures from 12 Yosys errors/timeouts, 12 Lean~4 errors/timeouts, and 1 missing observable output (\texttt{serv\_debug}).
Sparkle typechecks 11/59 raw (12/59 fixed) preprocessed modules whose emitted models omit outputs, memories, and submodule instances; the remaining designs fail at parsing (27), lowering (8), emission (2), or Lean~4 typechecking (11).

\section{Conclusion \& Future Work}
\label{sec:conclusion}

We presented \cyclith, a tool that automatically imports synthesizable SystemVerilog RTL into Rocq at the behavioral level with certified bit-precise cycle semantics.
Rather than lowering designs to synthesized netlists in an unverified stage, \cyclith decouples slang-based static elaboration from dynamic semantics formalized in Rocq via Typed IR, preserving procedural and concurrent constructs across multi-module hierarchies.
Entry admission, mixed-assignment cycle execution, certification contracts, and selective flattening are all mechanized in Rocq with kernel-checked proofs.
In future work, we plan to incrementally replace or validate frontend elaboration steps above Typed IR with verified components.
Furthermore, because the Typed IR architecture is not tied to a single proof assistant, a Lean~4 backend is under active development.

\end{document}